\documentclass[journal=jctcce,manuscript=article, layout = twocolumn]{achemso}
\setkeys{acs}{
  maxauthors=42,
  etalmode=firstonly
}
\usepackage[version=3]{mhchem}

\usepackage{graphicx}%
\usepackage{dcolumn}%
\usepackage{subcaption}
\usepackage{bm}%
\usepackage{amssymb}

\usepackage{multicol}
\usepackage[utf8]{inputenc}
\usepackage[T1]{fontenc}
\usepackage{siunitx}
\usepackage{amsmath}
\usepackage{array}
\usepackage{float}
\usepackage[normalem]{ulem} 
\usepackage[breaklinks=true]{hyperref}
\usepackage{braket}
\usepackage{xcolor}
\usepackage{fancyvrb}
\usepackage{tablefootnote}
\usepackage{cleveref}
\usepackage{threeparttable}
\usepackage[percent]{overpic}
\usepackage{xr}
\usepackage{booktabs}
\makeatletter
\newcommand{\tabcitenum}[1]{%
  \begingroup
    \let\@cite\NAT@citenum
    \citenum{#1}%
  \endgroup
}
\makeatother

\usepackage[font=footnotesize,labelfont=bf]{caption}
\usepackage[small]{titlesec}
\usepackage{etoolbox} %
\DefineVerbatimEnvironment{ColoredVerbatim}{Verbatim}
{formatcom=\color{blue}}
 \usepackage{placeins}

\newcommand\eqt{\hspace{0.17em}{=}\hspace{0.17em}}
\newcommand\pmt{\hspace{0.17em}{\pm}\hspace{0.17em}}
\newcommand\gt{\hspace{0.17em}{>}\hspace{0.17em}}
\newcommand\timest{\hspace{0.12em}{\times}\hspace{0.12em}}

\newcommand\intext{\hspace{0.17em}{\in}\hspace{0.17em}}

\newcommand\pt{\hspace{0.17em}{+}\hspace{0.17em}}

\newcommand{\br}{\mathbf{r}}

\newcommand{\bk}{\mathbf{k}}
\newcommand{\bR}{\mathbf{R}}

\newcommand{\bo}{\mathbf{0}}

\newcommand{\eikR}{e^{i\mathbf{k}\cdot\mathbf{R}}}
\newcommand{\hks}{h_{\mu\nu}^{\sigma\sigma'} (\bk)}

\newcommand{\SFigEcut}{S1} %
\newcommand{\SFigBi}{S5}   %
\newcommand{\SFigMoSOC}{S6}%

\title{Spin-orbit coupling from Gaussian pseudopotentials for bulk crystals, topological surfaces and moir\'e superlattices}

\author{Bibek Samal}\email{bibek.samal@physik.uni-regensburg.de}

\author{Jan Wilhelm}\email{jan.wilhelm@physik.uni-regensburg.de}
\affiliation{Institute of Theoretical Physics, Regensburg Center for Ultrafast Nanoscopy (RUN), and Halle-Berlin-Regensburg Cluster of Excellence CCE, University of Regensburg, 93053 Regensburg, Germany}

\let\oldmaketitle\maketitle
\let\maketitle\relax
\usepackage{textcomp}
\begin{document}
\begin{tocentry}
  \includegraphics[width=3.25in,height=1.75in,keepaspectratio]{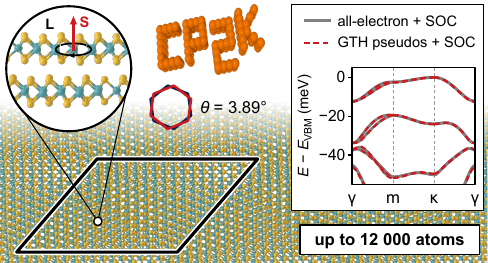}
\end{tocentry}

\linespread{1.1}
\fontsize{10}{12}\selectfont
\normalem

 \twocolumn[
  \begin{@twocolumnfalse}
    \oldmaketitle
    \begin{abstract}
\fontsize{10}{12}\selectfont

Predicting the electronic structure of molecules and materials containing heavy elements requires an accurate treatment of relativistic effects, most notably spin-orbit coupling (SOC).
Its ability to lift degeneracies of electronic levels has long been known from the fine structure of atomic spectra; in solids, SOC can split bands by several electronvolts and strongly modify band gaps.
Although SOC is routinely included in electronic-structure calculations, efficient formulations are needed for structurally complex systems such as large solvated molecules, interfaces, and disordered cells used in molecular-dynamics simulations.
Here, we implement perturbative SOC from Hartwigsen-Goedecker-Hutter (HGH) pseudopotentials in the program CP2K.
The SOC matrix elements are evaluated analytically in a Gaussian atomic-orbital basis, and their sparsity enables linear-scaling construction with the number of atoms.
Using k-point sampling, we benchmark the method for 88 crystals comprising alkali halides, elemental solids, and compound semiconductors.
With the TZV2P-MOLOPT basis, HGH SOC splittings agree with higher-level references with mean absolute deviations below 20~meV and mean relative deviations below 3\,\%.
For a slab of the  $\mathrm{Bi}_2\mathrm{Te}_3$, HGH SOC in CP2K reproduces the SOC-induced topological Dirac surface state, with bands above and below the Dirac point agreeing within 15~meV with plane-wave results. 
We then compute the flat moir\'e valence bands of twisted bilayer $\mathrm{MoTe_2}$ from a twist angle of $\theta=3.89^\circ$ (1302 atoms) down to $\theta=1.25^\circ$ (12\,642 atoms).
At $3.89^\circ$, the bands agree with all-electron bands within 1.2~meV, and all-electron calculations at $2.14^\circ$ confirm our results.
The approach therefore provides an accurate and computationally efficient treatment of SOC.

\vspace{0.5em}
  \end{abstract}
  \end{@twocolumnfalse}
  ]

\maketitle

\section{Introduction}

Ab initio calculations based on density functional theory (DFT)\cite{PhysRev.136.B864, PhysRev.140.A1133} have been successful in the efficient description of the structure and properties of materials.  However, the inclusion of relativistic effects, especially spin-orbit coupling (SOC)~\cite{ReiherWolf2015}, is required for the study of materials with heavy elements. 
SOC entangles the spin and orbital momentum degrees of freedom and affects the electronic structure. 
For example, the presence of SOC alters the band gap and valence ionization potential  (IP) of materials containing heavy elements such as Pb, Au and I;\cite{doi:10.1021/acs.jctc.6b00114} it also opens a small gap in graphene\cite{PhysRevB.75.041401} and lowers the fundamental gap in halide perovskites.\cite{doi:10.1021/jz401532q} Additionally, topological surface states in topological insulators (TIs) are a direct result of SOC.\cite{RevModPhys.82.3045, zhang2009topological} 
Beyond modifying the electronic structure, SOC enables the control of spin states and underpins a range of quantum phenomena and devices, including spintronics,\cite{dieny2020opportunities} the spin Hall effect,\cite{RevModPhys.87.1213} and spin field-effect transistors.\cite{jiang2019spin}  
These effects are actively explored in systems such as heterostructures, interfaces and moir\'e superlattices, which contain thousands of atoms in the unit cell. For such systems an accurate yet efficient SOC treatment is necessary. 

SOC can be incorporated into DFT through fully relativistic four-component or two-component all-electron (AE) formulations, or through perturbative corrections to scalar-relativistic states.
Well-established  implementations employ four-component AE methods or effective two-component Hamiltonians for molecules~\cite{https://doi.org/10.1002/jcc.10066,vanLenthe1996,Neese2005,Mitin2006,Peng2013}, and periodic solids~\cite{suzuki1999fully,10.1063/1.4940140,PhysRevB.99.205103,PhysRevB.103.245144,Desmarais2020PeriodicSOC,Franzke2024PeriodicSOC}.
Exact-decoupling and mean-field two-component Hamiltonians can approach
four-component results to sub-meV accuracy, while post-SCF, state-interaction,
and second-variational treatments commonly reproduce four-component SOC splittings within a few tens of meV\cite{Knecht2022X2CPCE,Cao2017SFX2CEOM,Cheng2018EOMX2CSOC,PhysRevMaterials.1.033803,Yeh2022PeriodicX2C,Vona2023SVLO,Liao2024PertVariationalSOC,Boettger2000SNSO,Netz2021MeanFieldSOC,ZhangCheng2022X2CAMFDCB,Ehrman2023DCBSNSO,Wang2025X2CTwoElectronReview,Repisky2025X2CModels,PhysRevB.70.035212,Franzke2024PeriodicSOC,Sikkema2009MMF,ChengGauss2014PertSOC,LiuCheng2018AMFSOC,Zhang2018FourComponentSOC,Pakdel2018,Desmarais2023}.
At the same time, simulations increasingly target large atomistic models with heavy elements, including solvated molecules, surfaces, interfaces, heterostructures, and disordered cells sampled in molecular-dynamics simulations.
For such systems, an accurate and efficient SOC augmentation to the underlying DFT calculation is essential.

For efficient SOC calculations, relativistic pseudopotentials (PPs)\cite{PhysRevLett.43.1494, PhysRevB.21.2630,doi:10.1021/cr2001383,PhysRevB.58.3641} provide an alternative to AE treatments.
A PP replaces the nucleus and chemically inert core electrons by an effective potential acting on the valence electrons, thereby reducing the number of explicitly treated electrons.
They can incorporate SOC directly and have been formulated in plane-wave, real-space, and localized atomic-orbital representations~\cite{PhysRevB.21.2630,PhysRevB.25.2103,Hybertsen1986,Theurich2001,DalCorso2005,Oda2005,FernandezSeivane2006,Naveh2007,Cuadrado2012,PhysRevB.58.3641,doi:10.1021/cr2001383,Kodali2025}, enabling efficient calculations for large periodic cells and molecular-dynamics simulations.

The CP2K program~\cite{Kuehne2020,Iannuzzi2026,Wilhelm2027} is particularly suitable for these applications because it scales to large, disordered cells~\cite{Vandevondele2012,Schade2022HundredsMillions}.
Within CP2K, perturbative SOC had previously been used in specialized excited-state and quasiparticle methods~\cite{Bussy2021,Malis2022,Vogt2025,v4zv-1pf9}.
It was combined with linear-response TDDFT for core-level $L_{2,3}$-edge and valence absorption spectroscopy~\cite{Bussy2021,Vogt2025}, formulated at the $\Delta$SCF level for nonadiabatic molecular dynamics including intersystem crossing~\cite{Malis2022}, and employed in periodic $GW$ band-structure calculations for monolayer transition-metal dichalcogenides~\cite{v4zv-1pf9}.
These developments demonstrated the utility of SOC in specific excited-state workflows, but SOC had not been implemented and systematically used as a general post-SCF DFT method across chemically diverse bulk materials and surfaces.
Here, we establish such a broadly applicable SOC capability in CP2K.

We employ the relativistic
Hartwigsen-Goedecker-Hutter (HGH) PPs~\cite{PhysRevB.58.3641},
parametrized using atom-centered Gaussians which  is especially advantageous with the Gaussian expansion of molecular orbitals in CP2K~\cite{Kuehne2020,Iannuzzi2026}.
The resulting SOC matrix elements reduce to real-space Gaussian integrals that are evaluated analytically.
For our perturbative post-SCF treatment, we first converge a scalar-relativistic Kohn-Sham DFT calculation without SOC and then diagonalize the SOC-augmented Kohn-Sham matrix (Sec.~\ref{sec:soc_formalism}).

We benchmark elemental crystals, alkali halides, and compound semiconductors against plane-wave calculations performed with the same HGH PPs in ABINIT~\cite{PhysRevB.78.045119,10.1063/5.0288278}; computational details and SO splittings in the band structure are given in Secs.~\ref{sec:compdet} and~\ref{sec:bulk_benchmarks}.
Using identical PPs isolates the accuracy of the Gaussian basis representation.
With the largest Gaussian basis employed here, TZV2P-MOLOPT~\cite{10.1063/1.2770708}, the mean absolute deviations between CP2K and ABINIT are 4, 12, and 16~meV for alkali halides, elemental materials, and compound semiconductors, respectively, and also remain below 20~meV relative to all-electron references~\cite{PhysRevMaterials.1.033803}.
We then demonstrate that for the \ce{Bi2Te3} surface, which hosts an SOC-induced topological Dirac surface state, the bands near the Dirac cone agree within 15~meV with ABINIT (Sec.~\ref{sec:bi2te3_surface}).
Finally, we compute flat moir\'e bands of twisted bilayer \ce{MoTe2} with twist angles from $\theta=3.89^\circ$ (1302 atoms) to $\theta=1.25^\circ$ (12\,642 atoms) (Sec.~\ref{sec:mote2}).

\section{Spin-Orbit Coupling Formalism}\label{sec:soc_formalism}

In this section, we discuss the well-known treatment of relativistic SOC effects. 
This topic has already been covered exhaustively in the literature~\cite{ReiherWolf2015, liu2017handbook,LIU201459, Liu10072010, https://doi.org/10.1002/qua.24600, 10.1063/1.3159445, https://doi.org/10.1002/cphc.201100682, peng2012exact,10.1063/1.4940140,PhysRevB.99.205103,PhysRevB.103.245144,KUTZELNIGG1997203,10.1063/1.2137315,10.1063/1.2436882,doi:10.1021/cr2001383,PhysRevB.58.3641,PhysRevMaterials.1.033803}. 
Nevertheless, we believe that an overview tailored to the pseudopotential-based SOC treatment used in this work is useful for readers who are less familiar with the formalism.
We begin with a one-particle Dirac Hamiltonian, discuss the importance of the electrons-only two-component (2c) formalism and the origin of SOC in the 2c formalisms (Sec.~\ref{sec:derivationSOC}). 
We then motivate and describe the incorporation of SOC using HGH pseudopotentials (Sec.~\ref{subsec:SOC_HGH}), followed by its perturbative inclusion within DFT (Sec.~\ref{sec:pert_SOC_DFT}).

\subsection{Relativistic two-component formalism for a single electron}\label{sec:derivationSOC}
A mathematically complete treatment of relativistic effects on a single electron in an external potential $V(\mathbf r)$ starts from the four-component (4c) Dirac equation. 
In atomic units, and in the absence of electron-electron interactions and external magnetic fields, the one-particle Dirac equation\cite{Dirac1928a} is given   by
 \begin{align}
 \hat{h}_{\mathrm D}\Psi_n(\mathbf r)
= \varepsilon_n\Psi_n(\mathbf r), \hspace{0.5em}
 \hat{h}_{\mathrm D}
 =
\begin{pmatrix}
V(\mathbf r) & c\,\hat{\boldsymbol{\sigma}}\cdot{\mathbf p} \\
c\,{\hat{\boldsymbol{\sigma}}}\cdot{\mathbf p} & V(\mathbf r){-}2c^2
\end{pmatrix} .
 \label{eq:dirac_hamiltonian}
\end{align}
Here, $c$ is the speed of light, $\hat{\boldsymbol{\sigma}}$ is the vector of Pauli
matrices, and ${\mathbf p}=-i\nabla$ is the momentum operator. The potential
$V(\mathbf r)$ in Eq.~\eqref{eq:dirac_hamiltonian} denotes
$V(\mathbf r)\mathbf 1_2$ in spin space. The 4c wave function is a bispinor,
\begin{equation}
\Psi_n(\mathbf r)
=
\begin{pmatrix}
\psi^\mathrm{L}_n(\mathbf r) \\
\psi^\mathrm{S}_n(\mathbf r)
\end{pmatrix}
=
\begin{pmatrix}
\psi^\mathrm{L}_{n\uparrow}(\mathbf r) \\
\psi^\mathrm{L}_{n\downarrow}(\mathbf r) \\
\psi^\mathrm{S}_{n\uparrow}(\mathbf r) \\
\psi^\mathrm{S}_{n\downarrow}(\mathbf r)
\end{pmatrix},
\label{eq:four_component_spinor}
\end{equation}
where both the large component $\psi^\mathrm{L}_n$ and the small component
$\psi^\mathrm{S}_n$ are two-component Pauli spinors.
The hat notation $\hat{O}$ in Eq.~\eqref{eq:dirac_hamiltonian} indicates operators that couple different spin components.

The numerical treatment of a 4c Hamiltonian is considerably more expensive than a non-relativistic or
scalar-relativistic Hamiltonian because electronic and positronic degrees of
freedom are represented simultaneously. Therefore, electronic-structure
calculations often replace the 4c problem by an electron-only two-component
(2c) problem. This is done by a block-diagonal decoupling transformation,
\begin{equation}
U^\dagger  \hat{h}_{\mathrm D} U
=
\begin{pmatrix}
 \hat{h}^{\mathrm{2c}}_+ & 0 \\
0 &  \hat{h}^{\mathrm{2c}}_-
\end{pmatrix} .
\label{eq:block_diagonalization}
\end{equation}
Here, $U$ is a $4{\times}4$ matrix-valued operator acting on spinor and spatial degrees of
freedom; after discretization in a finite basis, it becomes the corresponding
finite-dimensional transformation matrix. The block $ \hat{h}^{\mathrm{2c}}_+$ is
the positive-energy electronic Hamiltonian, while $ \hat{h}^{\mathrm{2c}}_-$ is the
negative-energy positronic Hamiltonian which is not used in 
electronic-structure calculations considered here. The decoupling~\eqref{eq:block_diagonalization} makes the
electronic and positronic eigenvalue problems independent. The electronic
problem then reads
\begin{align}
\begin{split}
& \hat{h}^{\mathrm{2c}}_+\phi_n(\mathbf r)
= \varepsilon_n\phi_n(\mathbf r)\,,
\\[0.5em]
&\phi_n(\mathbf r)
 \equiv
\begin{pmatrix}
\phi_{n\uparrow}(\mathbf r) \\
\phi_{n\downarrow}(\mathbf r)
\end{pmatrix}
= P_+ U^\dagger \Psi_n(\mathbf r)
\,, 
\end{split}
\label{eq:electronic_2c_problem}
\end{align}
The lowercase spinor $\phi_n$ is used to distinguish the 2c electronic spinor
from the 4c bispinor $\Psi_n$. The projector $P_+$ onto the electronic blocks is $P_+\eqt ((\mathbf 1_2, \mathbf 0_2),(\mathbf 0_2,\mathbf 0_2)) $.
If the decoupling~\eqref{eq:block_diagonalization} is exact, the 2c and 4c
descriptions~\eqref{eq:dirac_hamiltonian} and~\eqref{eq:electronic_2c_problem} give the same electronic eigenvalues~$\varepsilon_n$.

The operator $ \hat{h}^{\mathrm{2c}}_+$ is defined by the block
diagonalization in Eq.~\eqref{eq:block_diagonalization}. Its leading expansion
through order $c^{-2}$ gives the  Pauli Hamiltonian,
\cite{ReiherWolf2015}
\begin{equation}
 \hat{h}^{\mathrm{2c}}_+
=
 h_{\mathrm{SR}}
 + \hat{V}_{\mathrm{SOC}}
+\mathcal O(c^{-4})\,,
\label{eq:pauli_expansion}
\end{equation}
with the scalar-relativistic (SR) Hamiltonian which is diagonal in spin,
\begin{align}
 h_{\mathrm{SR}}
&= \frac{\mathbf p^2}{2} + V(\mathbf r) + \frac{-\mathbf p^4 +\nabla^2 V(\mathbf r) }{8c^2}\,. \label{eq-hSR}
\end{align}
The spin-orbit coupling operator is off-diagonal in spin,
\begin{equation}
 \hat{V}_{\mathrm{SOC}}
=
\frac{1}{4c^2}\,
\hat{\boldsymbol{\sigma}}\cdot
\left[
\nabla V(\mathbf r)\times\mathbf p
\right],
\label{eq:soc_pauli}
\end{equation}
coupling $\phi_{n\uparrow}$ and $\phi_{n\downarrow}$ in Eq.~\eqref{eq:electronic_2c_problem} via the Pauli matrices~$\hat{\boldsymbol{\sigma}}$.
For a spherically symmetric, atom-centred potential $V(\mathbf r)\eqt V(r)$, Eq.~\eqref{eq:soc_pauli} reduces to the familiar $\mathbf L\cdot\mathbf S$ form because $\nabla V(\mathbf r)\eqt\frac{dV}{dr}\frac{\mathbf r}{r}$ and $\mathbf r\times\mathbf p\eqt\mathbf L$:
\begin{equation}
 \hat{V}_{\mathrm{SOC}}
=
\frac{1}{4c^2}\frac{1}{r}\frac{dV}{dr}\,
\mathbf L\cdot{\hat{\boldsymbol{\sigma}}} \,.
\label{eq:soc_ldots}
\end{equation}

\subsection{SOC from HGH pseudopotentials} \label{subsec:SOC_HGH}

We now consider an isolated atom with one valence electron and a closed-shell core, for example, a silicon atom, where the $3s$ and $3p$ electrons are treated as valence electrons and the nucleus and the remaining $1s^2 2s^2 2p^6$ are taken together as an ionic core in an effective pseudopotential (PP).
One could try to represent this PP by a local effective potential $V^{\mathrm{PP}}(\br)$.
However, this is usually not flexible enough: as an example, a valence electron in an $s$ state and a valence electron in a $p$ state  scatter differently from the ionic core, so a single effective potential $V^{\mathrm{PP}}(\br)$ is not transferable enough between different $l$-quantum numbers of the valence electrons. 
To achieve  transferability of PP for different electronic states, PP usually include   angular-momentum-dependent projectors, leading to non-local potentials~$V^{\mathrm{PP}}(\br,\br')$.\cite{PhysRevLett.48.1425,PhysRevB.54.1703} 
The HGH pseudopotentials\cite{PhysRevB.58.3641} used here are also nonlocal. 

We now consider an electron with spinor wavefunction $\phi_n(\br)\eqt (\phi_{n\uparrow}(\mathbf r) ,\phi_{n\downarrow}(\mathbf r) )$ with coorresponding 2c Schrö\-dinger equation~\eqref{eq:electronic_2c_problem} and Pauli Hamiltonian~\eqref{eq:pauli_expansion}\,--\,\eqref{eq:soc_ldots}.
In a relativistic pseudopotential approach, the nuclear potential $V(\br)$, core electrons, and scalar-relativistic and SOC effects are replaced by an effective pseudopotential $\hat{V}^{\mathrm{PP}}(\mathbf r,\mathbf r')$.
Then, Eqs.~\eqref{eq:electronic_2c_problem}/\eqref{eq:pauli_expansion} turn into
\begin{equation}
 \frac{{\mathbf p}^2}{2} \,\phi_n(\mathbf r)
+
\int d\mathbf r'\,
\hat{V}^{\mathrm{PP}}(\mathbf r,\mathbf r')\,
\phi_n(\mathbf r')
=
\varepsilon_n \phi_n(\mathbf r)\,.
\label{eq:pp_kernel_schroedinger}
\end{equation}
The hat in $\hat{V}^{\mathrm{PP}}$ indicates that the pseudopotential may also act
in spin space; this is the case once SOC is included. 
The pseudopotential can be decomposed into a local  and non-local parts,
\begin{align}
    \hat{V}^{\mathrm{PP}}(\mathbf{r}, \mathbf{r'})
    = &\;\,V_{\mathrm{loc}}(r)\,\delta(\mathbf{r}-\mathbf{r'})\,\mathbf 1_2
     +
     V^{\mathrm{SR}}_\text{nl}(\mathbf{r}, \mathbf{r'})
     \,\mathbf 1_2 \nonumber
     \\[0.3em] &+
     \hat{V}^{\mathrm{SOC}}_\text{nl}(\mathbf{r}, \mathbf{r'})\,.
\label{eq:VPP}
\end{align}
The local part $V_{\mathrm{loc}}(r)$ is a smooth atom-centered radial potential; in HGH form it contains an error-function-screened Coulomb tail and short-range Gaussian corrections.~\cite{PhysRevB.58.3641}
Both nonlocal terms, $V^{\mathrm{SR}}_{\mathrm{nl}}(\mathbf{r},\mathbf{r}')$ and
$\hat{V}^{\mathrm{SOC}}_{\mathrm{nl}}(\mathbf{r},\mathbf{r}')$, are angular-momentum
dependent, because valence states with different $l$ penetrate and scatter from the
effective ionic core differently.
For a spherically symmetric atom, the total angular momentum $j$ is a good
quantum number. For each nonzero orbital angular momentum $l\gt0$, the
relativistic channels split into $j\eqt l\pmt1/2$. 
These two $j$-resolved channels are described by two pseudopotential kernels, $V_{l-1/2}(\mathbf r,\mathbf r')$ and $V_{l+1/2}(\mathbf r,\mathbf r')$. 
Recoupling the pseudopotential from the $j\eqt l\pmt 1/2$ representation to an orbital-angular-momentum and spin
representation yields a spin-averaged scalar-relativistic contribution~\cite{PhysRevB.58.3641},
\begin{align}
    &V^{\mathrm{SR}}_\text{nl} (\mathbf r, \mathbf{r^\prime}) = \sum_l \frac{l\,V_{l - 1/2}(\mathbf r, \mathbf{r^\prime}) + (l+1)V_{l + 1/2}(\mathbf r, \mathbf{r^\prime})}{2l + 1} \,,
 \end{align}
  and a
 spin-orbit   contribution which contains the difference of $V_{l-1/2}$ and $V_{l+1/2}$,\cite{PhysRevB.58.3641}
 \begin{align}
  &\hat{V}_\text{nl}^{\mathrm{SOC}} (\mathbf r, \mathbf{r^\prime}) = \frac{1}{2}\sum_{l>0} \Delta  V_l^{\mathrm{SOC}} (\mathbf r, \mathbf{r^\prime})\; \mathbf{L}\cdot{\hat{\boldsymbol{\sigma}}}\,, \label{eq:VSOCnl}
    \\[0.3em]
    &
      \Delta  V_l^{\mathrm{SOC}} (\mathbf r, \mathbf{r^\prime})
  =  \frac{2\left(V_{l + 1/2}(\mathbf r, \mathbf{r^\prime})
  - V_{l - 1/2}(\mathbf r, \mathbf{r^\prime})\right)}{2l + 1}\;. \end{align}
The SOC pseudopotential $\hat{V}_\text{nl}^{\mathrm{SOC}} (\mathbf r, \mathbf{r^\prime})$ is the analogue of Eq.~\eqref{eq:soc_ldots}:
The
local radial  factor $1/(4c^2r)\,dV/dr$ is replaced by a non-local, $l$-dependent kernel $\Delta  V_l^{\mathrm{SOC}} (\mathbf r, \mathbf{r^\prime})$,
while the $\mathbf L\cdot\hat{\boldsymbol{\sigma}}$ term remains.
Moreover, $\mathbf L$ acts on the space coordinate $\mathbf r'$.

In the HGH construction, $ \Delta V^{\mathrm{SOC}}_{l}(\mathbf{r},\mathbf{r'})$ is   represented  in a spherical expansion around the atomic nucleus, 
\begin{align}
  \Delta V^{\mathrm{SOC}}_{l}(\mathbf{r},\mathbf{r'})
  = \sum_{i,j=1}^{3}\;\sum_{m=-l}^{l}
   & Y_{lm}(\theta,\varphi)\,
    p^{l}_{i}(r)\,k^{l}_{ij}\,p^{l}_{j}(r')\,
   \nonumber
   \\ &\hspace{-1.3em}\times
    Y^{*}_{lm}(\theta',\varphi') \,,
  \label{eq:dvso}
\end{align}
using Gaussians $p^{l}_{i}(r)\eqt N r^{l+2(i-1)}\exp(-(r/r_l)^2/2)$ with normalization $N$, spherical harmonics $Y_{lm}$, and   SOC coefficients $k_{ij}^l$~\cite{PhysRevB.58.3641}.
The tabulated parameters are $r_l$ and  $k_{ij}^l$.
During pseudopotential generation for isolated atoms, the free parameters are optimized so that the pseudo atom reproduces the fully relativistic all-electron reference, in particular  selected occupied and unoccupied eigenvalues and the integrated charges inside an atomic sphere.\cite{PhysRevB.54.1703,PhysRevB.58.3641,krack2005pseudopotentials}

For a molecule or solid, Eq.~\eqref{eq:VPP} contains a sum of   atom-centred pseudopotential kernels over all atoms. In each term, $\mathbf r$, $\mathbf r'$, and the angular-momentum operator~$\mathbf L$ are then defined relative to the corresponding nucleus.

\subsection{Perturbative SOC   in periodic DFT}\label{sec:pert_SOC_DFT}

We now turn from the atomic pseudopotential formulation of Sec.~\ref{subsec:SOC_HGH} to periodic systems. As a starting point, consider a single electron moving in a crystal, without an explicit Coulomb interaction with other electrons. The effect of the ionic cores, and later in KS-DFT also the mean-field effect of the other valence electrons, is represented by effective one-particle potentials. 
We therefore remain within an effective single-particle description. 
Since the corresponding Hamiltonian is periodic under translations by Bravais lattice vectors~$\bR$, Bloch's theorem\cite{Bloch1929} applies. 
The electronic two-component spinor $\phi_n(\br)$ introduced in Eq.~\eqref{eq:electronic_2c_problem} is then labeled not only by a band index~$n$, but also by the crystal momentum~$\bk$:
\begin{align}
    \phi_{n\bk}(\mathbf r)
 &\equiv
\begin{pmatrix}
\phi_{n\bk\uparrow}(\mathbf r) \\
\phi_{n\bk\downarrow}(\mathbf r)
\end{pmatrix}\,.
\end{align} 

Because we work within CP2K, the spin-up and spin-down components of the spinor are expanded in atom-centered Gaussian basis functions.\cite{Kuehne2020,Iannuzzi2026,10.1063/1.2770708} We denote by $\phi^\bR_\nu(\br)$ a Gaussian basis function~$\nu$ localized on an atom in the unit cell translated by the lattice vector~$\bR$. The Bloch spinor is expanded as a basis of Gaussians as
\begin{align}
\phi_{n\mathbf{k}\sigma}(\br)& = \sum_\mu C_{ \mu n}^\sigma(\mathbf{k})\sum_{\bR}\eikR\,\phi^\bR_\mu(\br)\,,\label{kpointsbf}
 \end{align}
 where $\sigma\intext\{\uparrow,\downarrow\}$ denotes a spin component and $C_{\mu n}^\sigma(\bk)$ are the molecular-orbital (MO) coefficients. 
 The sum over $\bR$ guarantees Bloch's theorem, $ \phi_{n\bk}(\mathbf r\pt\bR)\eqt \eikR \,\phi_{n\bk}(\mathbf r)$. 

In pseudopotential KS-DFT, the nuclei and core electrons are described by the pseudopotential $\hat{V}^\text{PP}$ from Eq.~\eqref{eq:VPP}, while the Hartree and exchange-correlation effects of the valence electrons enter through the local potential $v_\text{Hxc}(\br)$. Adding this local KS potential to the one-particle pseudopotential equation~\eqref{eq:pp_kernel_schroedinger} gives
\begin{align}
\left[ \frac{{\mathbf p}^2}{2} + v_\text{Hxc}(\br) \right]\phi_{n\bk\sigma}(\mathbf r)\;
+&\sum_{\sigma'}
\int d\mathbf r'\,
{V}^{\mathrm{PP}}_{\sigma\sigma'}(\mathbf r,\mathbf r')\,
\phi_{n\bk\sigma'}(\mathbf r')
\nonumber\\&
=
\varepsilon_{n\bk}\, \phi_{n\bk\sigma}(\mathbf r)\,, \label{eq:KSeq_spinor}
 \end{align}
with
\begin{align}
   {V}^{\mathrm{PP}}_{\sigma\sigma'}(\mathbf r,\mathbf r') =  
   \braket{\sigma| \hat{V}^{\mathrm{PP}}(\mathbf{r}, \mathbf{r'})|\sigma'}\,.
\end{align}

To obtain a matrix equation for $C^\sigma_{\mu n}(\bk)$ to be solved in the Gaussian Bloch basis, one inserts Eq.~\eqref{kpointsbf} into Eq.~\eqref{eq:KSeq_spinor}, projects onto an atom-centered Gaussian function~$\phi_\mu^\mathbf{0}(\br)$ in the unit cell~$\bo$, and integrates over real space. This gives the generalized eigenvalue equation for computing $C_{\mu n}^\sigma(\bk)$
\begin{align}
\sum_{\nu\sigma'}  \hks \, C_{ \nu n}^{\sigma'}(\mathbf{k})
=
\sum_\nu  S_{\mu\nu}(\bk) \, C_{ \nu n}^\sigma(\mathbf{k})
\,  \varepsilon_{n\bk}  \,,\label{e18a}
\end{align}
from the Kohn-Sham matrix 
\begin{align}
 \hks & = \sum_\bR \,\eikR \int d\br\,d\br'\;\phi_\mu^\bo(\br)
\,\Bigg\{\left[ \frac{{\mathbf p}^2}{2} + v_\text{Hxc}(\br) \right]
\nonumber
\\
&\;\times \delta(\br-\br')\,\delta_{\sigma\sigma'}+{V}^{\mathrm{PP}}_{\sigma\sigma'}(\mathbf r,\mathbf r')\Bigg\}\,\phi_\nu^\bR(\br')\label{e18}
\;,
\end{align}
and the overlap matrix 
\begin{align}
 &S_{\mu\nu} (\bk)  = \sum_\bR \,\eikR 
 \int d\br\;\phi_\mu^\bo(\br) \,\phi_\nu^\bR(\br)\,.
 \label{e19}
\end{align} 
$S_{\mu\nu}(\bk)$ is independent of spin because the spatial Gaussian basis is the same for both spin components.

Eq.~\eqref{e18a} could be solved self-consistently as a fully two-component KS problem by constructing the electron density from the spinor eigenstates and updating $v_\text{Hxc}$ until convergence. In this work, we instead use a perturbative, post-SCF treatment of SOC, as in the second-variational strategy commonly used for band-structure calculations.\cite{PhysRevMaterials.1.033803} We first perform a closed-shell SCF calculation  without SOC. 
This calculation uses the local and scalar-relativistic parts of the HGH pseudopotential~\eqref{eq:VPP} and yields spin-degenerate SOC-free KS eigenvalues $\varepsilon_{n\bk}$ together with the SOC-free MO coefficients~$C_{\mu n}(\bk)$. 
The non-local HGH SOC operator is  transformed to the SOC-free KS states and added after the SCF cycle:
\begin{equation}
  h^{\mathrm{KS+SOC}}_{n\sigma,\,n'\sigma'}(\mathbf{k})
  = \delta_{nn'}\,\delta_{\sigma\sigma'}\,
    \varepsilon_{n\bk}
  + V^{\mathrm{SOC}}_{n\sigma,n'\sigma'}(\mathbf{k})\,.
  \label{eq:hksoc}
\end{equation}
The first term is diagonal in band and spin indices and contains the   SOC-free band structure. 
The second term contains the SOC matrix elements, which are in general non-diagonal in the product space of SOC-free bands and spin indices; they can therefore mix spin components and couple different bands:
\begin{align}
&    V_{n \sigma,n'\sigma^\prime}^{\mathrm{SOC}} (\mathbf k) = \sum_{\mu \nu} C_{\mu n}^* (\mathbf k) \,V_{\mu\sigma,\nu\sigma'}^{\mathrm{SOC}} (\mathbf k)\, C_{\nu n^\prime} (\mathbf k)\,,
\\
  &   V_{\mu\sigma,\nu\sigma'}^{\mathrm{SOC}} (\mathbf k) = \sum_\mathbf{R} e^{i\mathbf{k\cdot R}}\;
  V_{\mu\sigma,\nu\sigma'}^{\mathrm{SOC}} (\bR)\,, 
  \\[0.1em]
& V_{\mu\sigma,\nu\sigma'}^{\mathrm{SOC}} (\bR) =  {\int} d\mathbf{r} \,d\mathbf{r}'\, \phi_{\mu}^\mathbf{0} (\mathbf{r}){V}^{\mathrm{SOC}}_{\sigma\sigma'}(\br,\br')
 \phi_{\nu}^\mathbf{R} (\mathbf{r}^\prime)\,,\label{eq:spatialint}
 \\[0.4em]
& {V}^{\mathrm{SOC}}_{\sigma\sigma'}(\br,\br') =
  \langle    \sigma | \hat{V}^{\mathrm{SOC}}_\text{nl} (\mathbf{r}, \mathbf{r^\prime}) | \sigma^\prime \rangle\;. \label{eq:VSOCssprrp}
\end{align}
Note that $V_{\mu\sigma,\nu\sigma'}^{\mathrm{SOC}} (\mathbf k)$ is Hermitian, as   shown in the SI.

To obtain the working expression used in the implementation,
we make the sum over atoms and their periodic images explicit.
Let $A$ label an atom in the reference cell, with position
$\boldsymbol{\tau}_A$, and let $\mathbf T$ denote the cell vector of the periodic image of~$A$.
Coordinates relative to this image and the corresponding HGH
projectors are defined as
\begin{align}
\mathbf r_{A\mathbf T}&
=
\mathbf r-\boldsymbol{\tau}_A-\mathbf T\,,
\\[0.5em]
\chi_{ilm}^{A\mathbf T}(\mathbf r)
&=
p_i^{Al}(r_{A\mathbf T})\,
Y_{lm}(\hat{\mathbf r}_{A\mathbf T})\;.
\label{eq:soc_projector}
\end{align}
The required integrals between an HGH projector and
an atomic-orbital basis function in Eq.~\eqref{eq:spatialint}  are
\begin{equation}
\mathcal P_{\mu,ilm}^{A\mathbf T}(\mathbf R)
=
\int d\mathbf r\;
\chi_{ilm}^{A\mathbf T}(\mathbf r)\,
\phi_\mu^\mathbf R(\mathbf r)\, .
\label{eq:soc_projector_overlap}
\end{equation}
These projector-overlap integrals are the only spatial integrals required to construct the SOC matrix.
Because both functions are Gaussians, they can be evaluated analytically.
The angular-momentum matrix elements  are available directly in closed form:
\begin{align}
&%
\langle lm|
\hat L_\alpha
|lm'\rangle
=
\begin{cases}
\dfrac{1}{2}
\left(
\Lambda_{mm'}^{(l,+)}
+
\Lambda_{mm'}^{(l,-)}
\right),
& \alpha=x\,,
\\[0.7em]
\dfrac{1}{2i}
\left(
\Lambda_{mm'}^{(l,+)}
-
\Lambda_{mm'}^{(l,-)}
\right),
& \alpha=y\,,
\\[0.7em]
m\,\delta_{mm'},
& \alpha=z\,,
\end{cases} \label{eq:L}
\\[0.8em]
&
\Lambda_{mm'}^{(l,\pm)}
=
\sqrt{l(l+1)-m'(m'\pm1)}
\,
\delta_{m,m'\pm1}\,.
\end{align}

Inserting the HGH kernel~\eqref{eq:VSOCnl}/\eqref{eq:dvso}
into Eq.~\eqref{eq:spatialint}/\eqref{eq:VSOCssprrp} gives the  $\alpha\eqt x,y,z$ components of the SOC matrix,
\begin{align}
V_{\mu\nu}^{\mathrm{SOC},(\alpha)}(\mathbf R)
=
\frac{1}{2}
& 
\sum_{A\mathbf T}
\sum_{i,j=1}^{3}
\sum_{l>0}
\sum_{m,m'=-l}^{l}\hspace{-0.4em}\left[
\mathcal P_{\mu,ilm}^{A\mathbf T}(\mathbf 0)
\right]^*
\nonumber\\[0.5em]
&\times
k_{ij}^{Al}\;
\langle lm|
\hat L_\alpha
|lm'\rangle\;\mathcal P_{\nu,jlm'}^{A\mathbf T}(\mathbf R)\,,
\label{eq:soc_spatial_components}
\end{align}
and the complete SOC matrix~\eqref{eq:spatialint} is obtained by a scalar product with the Pauli matrices,
\begin{equation}
V_{\mu\sigma,\nu\sigma'}^{\mathrm{SOC}}(\mathbf R)
=
\sum_{\alpha=x,y,z}
\left(\sigma_\alpha\right)_{\sigma\sigma'}
V_{\mu\nu}^{\mathrm{SOC},(\alpha)}(\mathbf R)\,.
\label{eq:soc_spin_contraction}
\end{equation}

Equation~\eqref{eq:soc_spatial_components} is the central working
expression of the implementation.
The nominal six-dimensional integral in
Eq.~\eqref{eq:spatialint} factorizes into products of two-center integrals~\eqref{eq:soc_projector_overlap} between Gaussian atomic orbitals and Gaussian HGH projectors.
These integrals are evaluated analytically and also the angular momentum operator is evaluated analytically via $\langle lm|
\hat L_\alpha
|lm'\rangle$ in Eq.~\eqref{eq:L}.
No real-space quadrature or numerical differentiation is therefore
required for constructing the SOC matrix elements.
The rapid spatial decay of Gaussians enables screening for negligible elements in Eq.~\eqref{eq:soc_projector_overlap} based on the distance of projector and basis function, making the real-space construction sparse for extended systems.

Diagonalizing $h^{\mathrm{KS+SOC}}(\mathbf{k})$ from Eq.~\eqref{eq:hksoc} yields the
two-component (spinor) band structure $\varepsilon^{(j)}_{\bk}$,
\begin{equation}
  \sum_{n'\sigma'}
    h^{\mathrm{KS+SOC}}_{n\sigma,\,n'\sigma'}(\mathbf{k})\,
    C^{(j)}_{n'\sigma'}(\mathbf{k})
  = \varepsilon^{(j)}_{\bk}\,
    C^{(j)}_{n\sigma}(\mathbf{k}),
  \label{eq:spinor}
\end{equation}
where $j$ labels the final 2c spinor bands and $C^{(j)}_{n\sigma}(\mathbf{k})$ are their expansion coefficients in the basis of SOC-free KS states and spin functions.

In principle, the SOC matrix elements $V_{n \sigma,n^\prime\sigma^\prime}^{\mathrm{SOC}}(\bk)$ can be evaluated for all SOC-free KS states $n,n'$. 
The matrix in Eq.~\eqref{eq:spinor} then
has the size $2N_\mathrm{AO} \times 2N_\mathrm{AO}$ at every $\mathbf{k}$ point. Diagonalizing this matrix becomes expensive for large systems, such as the moir\'e supercells studied below. 
 We therefore keep only the states within an energy window around the gap.
At each $\mathbf{k}$ point, we take the valence-band maximum $\varepsilon_\mathrm{VBM}(\mathbf{k})$
and the conduction-band minimum $\varepsilon_\mathrm{CBM}(\mathbf{k})$ of the SOC-free
calculation. We then keep the occupied states up to an energy $W_\mathrm{o}$ below the VBM
and the unoccupied states up to an energy $W_\mathrm{v}$ above the CBM:
\begin{equation}
  \varepsilon_\mathrm{VBM}(\mathbf{k}) - W_\mathrm{o} \;\le\; \varepsilon_{n\mathbf{k}}
  \;\le\; \varepsilon_\mathrm{CBM}(\mathbf{k}) + W_\mathrm{v}.
  \label{eq:soc_window}
\end{equation}
The SOC Hamiltonian is built and diagonalized only for these $N_\mathcal{W}(\mathbf{k})$ states.
The matrix size thus drops from $2N_\mathrm{AO}$ to $2N_\mathcal{W}(\mathbf{k})$, which reduces
the computational cost considerably.
The two widths can be chosen independently, so that the occupied and virtual manifolds are truncated separately. The limit $W_\text{o},W_\text{v}\,{\rightarrow} \,\infty$ recovers the full, unrestricted treatment in which all states contribute.

\section{Benchmark Design and Computational Details}\label{sec:compdet}

The calculations are designed to establish the accuracy of spin-orbit (SO) splittings obtained with the perturbative HGH-SOC implementation in CP2K.
To identify the origin of any deviations, we use a two-step benchmark strategy.
First, we perform systematically converged plane-wave calculations with ABINIT using HGH pseudopotentials and compare them with all-electron reference results.
This establishes the accuracy of basis-set converged HGH results that serve as the internal reference for CP2K.
Second, we compare SO splittings from CP2K directly with ABINIT using the same HGH pseudopotentials.
Because the PBE functional, crystal structures, and pseudopotential parametrization are kept fixed, the remaining deviations reflect the Gaussian basis representation used in  CP2K.

The  benchmark comprises 88 crystals divided into alkali halides, elemental materials, and compound semiconductors.
It includes SO splittings of semicore, valence, and conduction states over a broad energy range.
The crystal structures, lattice parameters, $\mathbf{k}$-point meshes, and band-structure paths are taken from Ref.~\citenum{PhysRevMaterials.1.033803}.
The all-electron reference splittings computed from WIEN2k~\cite{blaha2001wien2k,Blaha2020WIEN2k,PhysRevB.64.153102} and FHI-aims~\cite{BLUM20092175,Abbott2026} are taken from the same work.
The WIEN2k values use self-consistent SOC with an augmented-plane-wave (APW) basis and additional Dirac-type $p_{1/2}$ orbitals.\cite{blaha2001wien2k}
The FHI-aims  values  use non-self-consistent SOC with a numeric atom-centered-orbital (NAO) basis.\cite{BLUM20092175}
We refer to these as the APW + $p_{1/2}$ SC SOC and NAO NSC SOC references, respectively.

All calculations use the PBE exchange-correlation functional.\cite{PhysRevLett.77.3865}
In CP2K, the Kohn-Sham orbitals are expanded in DZVP-MOLOPT-GTH, TZVP-MOLOPT-GTH, or TZV2P-MOLOPT-GTH Gaussian basis sets.\cite{10.1063/1.2770708}
We use all three basis sizes to quantify convergence of the HGH SO splittings with respect to the Gaussian basis.
The electron density and Hartree potential are represented with an auxiliary plane-wave basis in the Gaussian and plane waves (GPW) scheme using a cutoff of 500 Ry.\cite{VANDEVONDELE2005103}
Unless stated otherwise, all scalar-relativistic states are included when constructing the SOC Hamiltonian.

The ABINIT calculations use a plane-wave (PW) basis with the same PBE functional and HGH pseudopotentials.
The production calculations use a cutoff of 150 Ha and 100 bands unless stated otherwise, as justified by convergence tests in the Supporting Information (SI), Figure~\SFigEcut.
ABINIT and CP2K both add SOC non-self-consistently after the self-consistent-field (SCF) calculation.
For few materials, ABINIT's treatment of HGH projectors modifies the HGH pseudopotential and for those materials, we instead use relativistic norm-conserving Vanderbilt pseudopotentials from the PseudoDojo dataset.\cite{VANSETTEN201839,PhysRevB.88.085117}

For the \ce{Bi2Te3} slab (Sec.~\ref{sec:bi2te3_surface}), the cell of five quintuple layers contains 25 atoms in a hexagonal cell with $a\eqt b\eqt4.386$\,\AA{} and $c\eqt112$\,\AA{}.
CP2K and ABINIT use the PBE functional and the same HGH pseudopotentials, and both add SOC non-self-consistently.
In CP2K, all states enter the SOC matrix; no energy window is applied.
Both codes sample the Brillouin zone with a $6\timest6\timest1$ $\mathbf{k}$-point mesh, and the ABINIT bands in Figure~\ref{fig:bi2te3}(c) use a PW cutoff of 25~Ha.
Increasing the cutoff from 25 to 50~Ha changes the ABINIT bands by at most 0.05~meV (Figure~\SFigBi\ of the SI).
The slab structure is provided with the data of this work (Data availability).

For twisted bilayer \ce{MoTe2} (Sec.~\ref{sec:mote2}), all codes use the relaxed moir\'e cells published with Ref.~\citenum{zhang2024polarization}, with in-plane lattice constants of 51.433, 63.522, 93.752 and 160.267~\AA{} for $\theta\eqt3.89^\circ$, $3.15^\circ$, $2.14^\circ$ and $1.25^\circ$ and a cell height of 25~\AA{}.
All SCF calculations use the PBE functional and sample the Brillouin zone at the $\Gamma$ point only.
At $3.89^\circ$, the 20 uppermost valence states from a $\Gamma$-point SCF and from an SCF with a $4\timest4\timest1$ $\mathbf{k}$-point mesh differ by at most 0.001~meV along the band path [Figure~\SFigMoSOC(a)].
The CP2K calculations use the DZVP-MOLOPT-GTH and TZV2P-MOLOPT-GTH basis sets and HGH pseudopotentials with 14 valence electrons for Mo and 6 for Te.

The AE calculations use FHI-aims~\cite{BLUM20092175,Abbott2026} with the light default settings for integration grids and basis functions and the atomic zeroth-order regular approximation; SOC is added non-self-consistently after the SCF~\cite{PhysRevMaterials.1.033803}.
Tests of the FHI-aims settings are described in the SI.

\FloatBarrier

\section{Accuracy of HGH-SOC}\label{sec:bulk_benchmarks}

\begin{figure*}[t!]
\centering
\begin{overpic}[width=\linewidth]{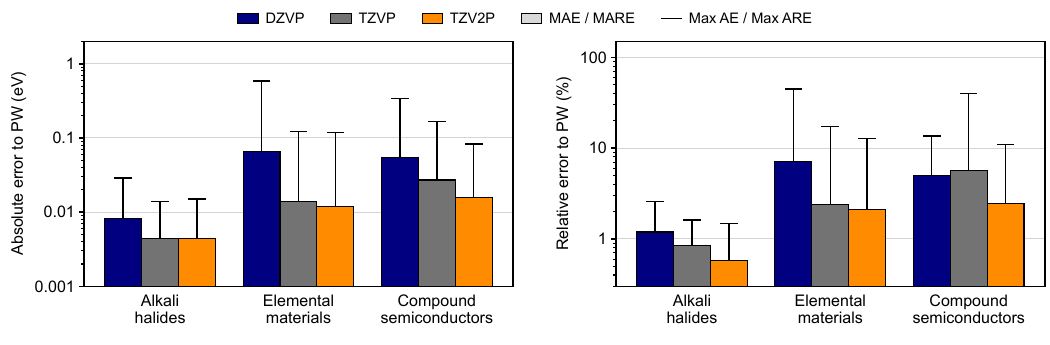}
  \put(0.5,27.5){\scriptsize\fontfamily{phv}\selectfont\textbf{(a)}}
  \put(50.5,27.5){\scriptsize\fontfamily{phv}\selectfont\textbf{(b)}}
\end{overpic}
\begin{overpic}[width=\linewidth]{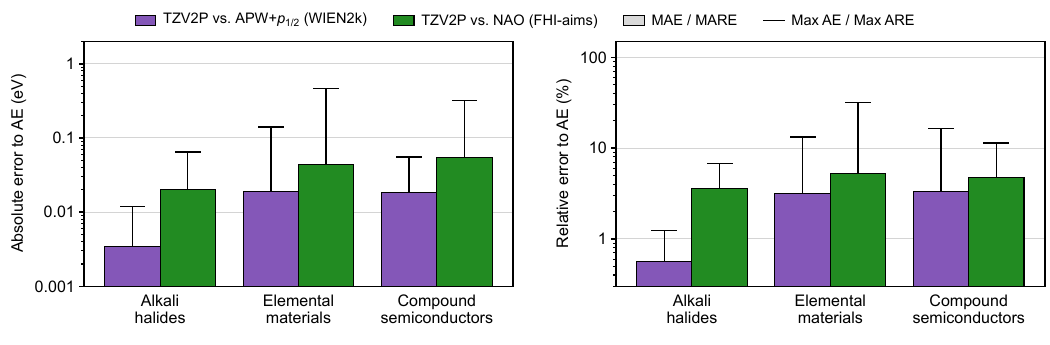}
  \put(0.5,27.5){\scriptsize\fontfamily{phv}\selectfont\textbf{(c)}}
  \put(50.5,27.5){\scriptsize\fontfamily{phv}\selectfont\textbf{(d)}}
\end{overpic}
\caption{Accuracy of PBE-HGH-SOC in CP2K for three material classes, expressed as absolute errors (eV, left panel) and relative errors in \% (right panel).  (a,\,b)~PBE-HGH-SOC with the DZVP-, TZVP-, TZV2P-MOLOPT-GTH basis sets relative to the PW-PBE-HGH-SOC in ABINIT; (c,\,d)~the TZV2P-MOLOPT-GTH relative to the APW + $p^{1/2}$ SC SOC (WIEN2k) and NAO SOC NSC (FHI-aims). For each class, the bar gives the mean absolute (relative) error MAE (MARE), averaged over the number of systems in that class, and the whisker extends to the corresponding maximum Max~AE [Max~ARE]. Note the logarithmic ordinate. Raw data in Tables~\ref{table_alkali_halides}, \ref{table_elements}, and \ref{table_cs}.}
 \label{fig:pwvsgto}
\end{figure*}

In this section, we assess the accuracy of PBE-HGH-SOC in CP2K
for spin-orbit (SO) splittings in electronic band structures.
We employ the DZVP-MOLOPT-GTH, TZVP-MOLOPT-GTH, and
TZV2P-MOLOPT-GTH basis sets, abbreviated hereafter as DZVP,
TZVP, and TZV2P, respectively.
All SO splittings are reported in
Tables~\ref{table_alkali_halides}, \ref{table_elements}, and
\ref{table_cs}, together with the corresponding $k$-point and
the SOC-free band energy, which identify the states included
in the benchmark.
Figure~\ref{fig:pwvsgto} summarizes both the convergence with
respect to the Gaussian basis and the comparison with
independent all-electron SOC calculations.

\begin{table*}[tbp]
\centering
\begin{threeparttable}
\caption{SO splittings (in eV) for alkali halides, computed using PBE functional. The reference AE results are taken from Ref.~\citenum{PhysRevMaterials.1.033803}. We compute SO splitting with HGH PPs obtained using ABINIT with a PW basis, and CP2K with the Gaussian basis sets DZVP-MOLOPT-GTH, TZVP-MOLOPT-GTH, and TZV2P-MOLOPT-GTH, denoted simply as DZVP, TZVP, and TZV2P in the table. The $\epsilon - \epsilon_{\mathrm{VBM}}(\mathbf{k})$ gives non-relativistic energy of the states, relative to the highest occupied state at the same $\mathbf{k}$-point, obtained with CP2K (DZVP). }
\setlength{\tabcolsep}{4pt}
\begin{tabular}{l l c c c c c c c c}
\hline\hline

  &  & 
&   &\multicolumn{2}{c}{Ref.~SO Split (eV)~\cite{PhysRevMaterials.1.033803}}
& \multicolumn{4}{c}{PBE-HGH SO Split (eV)} \\

\cmidrule(r){5-6}
\cmidrule(l){7-10}

& & & & WIEN2k &  FHI-aims & ABINIT & \multicolumn{3}{c}{CP2K} \\
\cline{8-10}

 \shortstack[c]{Crystal \\ structure} & Material &  \shortstack[c]{k-\\point} & \shortstack[c]{$\epsilon - \epsilon_{\mathrm{VBM}}(\mathbf{k})$ \\ (eV), CP2K \\ (DZVP)}
 & \shortstack[c]{APW+$p^{1/2}$ \\ SOC \\ SC}
 & \shortstack[c]{NAO \\ SOC \\ NSC}
 & \shortstack[c]{PW}
 & \shortstack[c]{DZVP}
 & \shortstack[c]{TZVP}
 & \shortstack[c]{TZV2P} \\
\hline

RS  &  LiF  &  $\Gamma$  & 0.000 & 0.064 & 0.061 & 0.064 & 0.064 & 0.064 & 0.064 \\ 
RS  &  NaF  &  $\Gamma$  & 0.000 & 0.062 & 0.059 & 0.062 & 0.062 & 0.063 & 0.062 \\ 
RS  &  LiCl  &  $\Gamma$  & 0.000 & 0.133 & 0.131 & 0.134 & 0.132 & 0.133 & 0.133 \\ 
RS  &  NaCl  &  $\Gamma$  & 0.000 & 0.127 & 0.126 & 0.128 & 0.127 & 0.127 & 0.128 \\ 
RS  &  KF  &  $\Gamma$  & 0.000 & 0.063 & 0.059 & 0.063 & 0.062 & 0.062 & 0.063 \\ 
RS  &  KCl  &  $\Gamma$  & 0.000 & 0.123 & 0.121 & 0.124 & 0.123 & 0.123 & 0.123 \\ 
RS  &  LiBr  &  $\Gamma$  & 0.000 & 0.538 & 0.555 & 0.545 & 0.538 & 0.542 & 0.542 \\ 
RS  &  NaBr  &  $\Gamma$  & 0.000 & 0.515 & 0.533 & 0.521 & 0.516 & 0.518 & 0.519 \\ 
RS  &  KBr  &  $\Gamma$  & 0.000 & 0.489 & 0.505 & 0.492 & 0.491 & 0.493 & 0.493 \\ 
RS  &  RbF  &  $\Gamma$  & 0.000 & 0.081 & 0.078 & 0.082* & 0.080 & 0.080 & 0.080 \\ 
RS  &  RbCl  &  $\Gamma$  & 0.000 & 0.134 & 0.133 & 0.134* & 0.132 & 0.133 & 0.133 \\ 
RS  &  RbBr  &  $\Gamma$  & 0.000 & 0.492 & 0.509 & 0.497 & 0.492 & 0.495 & 0.494 \\ 
RS  &  LiI  &  $\Gamma$  & 0.000 & 1.104 & 1.179 & 1.127 & 1.098 & 1.115 & 1.114 \\ 
RS  &  NaI  &  $\Gamma$  & 0.000 & 1.056 & 1.129 & 1.079 & 1.056 & 1.069 & 1.068 \\ 
RS  &  KI  &  $\Gamma$  & 0.000 & 1.001 & 1.069 & 1.021 & 1.003 & 1.010 & 1.010 \\ 
RS  &  RbI  &  $\Gamma$  & 0.000 & 0.987 & 1.055 & 1.010 & 0.989 & 0.996 & 0.995 \\ 
RS  &  CsF  &  $\Gamma$  & -4.786 & 1.647 & 1.743 & 1.677 & 1.616$^\dagger$ & 1.539$^\dagger$ & 1.541$^\dagger$ \\ 
CSCL & CsBr & $\Gamma$ & 0.000 & 0.550 & 0.572 & 0.556* & 0.546 & 0.549 & 0.548\\
CSCL  &  CsCl  &  $\Gamma$  & -6.055 & 1.623 & 1.711 & 1.651 & 1.598$^\dagger$ & 1.501$^\dagger$ & 1.503$^\dagger$ \\ 
RS  &  CsCl  &  $\Gamma$  & -5.832 & 1.599 & 1.686 & 1.632 & 1.579$^\dagger$ & 1.483$^\dagger$ & 1.484$^\dagger$ \\ 
CSCL  &  CsI  &  $\Gamma$  & -7.134 & 1.610 & 1.692 & 1.634 & 1.588$^\dagger$ & 1.487$^\dagger$ & 1.488$^\dagger$ \\ 
\hline
MAE & & & & & 0.023 & 0.008 & 0.001 & 0.004 & 0.003 \\
MSE & & & & & -0.021 & -0.008 & 0.000 & -0.003 & -0.003 \\
SD & & & & & 0.030 & 0.010 & 0.002 & 0.005 & 0.004 \\
MAX & & & & & 0.075 & 0.023 & 0.006 & 0.013 & 0.012 \\
\hline
\hline
\\[-0.85em]
\label{table_alkali_halides}
& & & & & & PW & \shortstack[c]{DZVP \\$+$7sp} & \shortstack[c]{TZVP\\$+$7sp} & \shortstack[c]{TZV2P\\$+$7sp} \\
\midrule
RS & CsF & $\Gamma$ & -4.786 & & & 1.677 & 1.681 & 1.682 & 1.682\\
CSCL & CsCl & $\Gamma$ & -6.055 &  &  & 1.651 & 1.654 & 1.654 & 1.654 \\
RS & CsCl & $\Gamma$ & -5.832 & & & 1.632 & 1.635 & 1.635 & 1.634  \\
CSCL & CsI & $\Gamma$ & -7.134 & & & 1.634 &  1.640 & 1.639 & 1.638\\

\bottomrule
\end{tabular}
\begin{tablenotes}[flushleft]
\footnotesize
\item[*] ABINIT value obtained with norm-conserving fully-relativistic PPs (ONCVPSP) from pseudo-dojo v0.5 dataset.\cite{VANSETTEN201839, PhysRevB.88.085117}
\item[$\dagger$]  These  SO splittings correspond to Cs semicore states lying several eV below the VBM. The standard Cs MOLOPT-GTH basis sets used here have a maximum Gaussian exponent of 1.0~$a_0^{-2}$\ and therefore do not contain sufficiently tight Cs primitives to describe these semicore states. We therefore exclude these entries from the CP2K error statistics. Results obtained with Cs basis sets augmented by tight s- and p-functions are also given at the end of this table; exponents, convergence tests, and further details are given in the SI.
\end{tablenotes}
\end{threeparttable}
\end{table*}

\begin{table*}[tbp]
\centering
\caption{SO splittings (in eV) for elemental materials; columns as in Table~\ref{table_alkali_halides}.}
\setlength{\tabcolsep}{4pt}
\begin{tabular}{l l c c c c c c c c}
\hline\hline

  &  & 
&   &\multicolumn{2}{c}{Ref.~SO Split (eV)~\cite{PhysRevMaterials.1.033803}}
& \multicolumn{4}{c}{PBE-HGH SO Split (eV)} \\

\cmidrule(r){5-6}
\cmidrule(l){7-10}

& & & & WIEN2k &  FHI-aims & ABINIT & \multicolumn{3}{c}{CP2K} \\
\cline{8-10}

 \shortstack[c]{Crystal \\ structure} & Material &  \shortstack[c]{k-\\point} & \shortstack[c]{$\epsilon - \epsilon_{\mathrm{VBM}}(\mathbf{k})$ \\ (eV), CP2K \\ (DZVP)}
 & \shortstack[c]{APW+$p^{1/2}$ \\ SOC \\ SC}
 & \shortstack[c]{NAO \\ SOC \\ NSC}
 & \shortstack[c]{PW}
 & \shortstack[c]{DZVP}
 & \shortstack[c]{TZVP}
 & \shortstack[c]{TZV2P} \\
\hline

FCC  &  Ne  &  $\Gamma$  & 0.000 & 0.107 & 0.103 & 0.107 & 0.108 & 0.109 & 0.108 \\ 
FCC  &  Al  &  W  & 0.000 & 0.017 & 0.017 & 0.017 & 0.016 & 0.017 & 0.017 \\ 
DIA  &  Si  &  $\Gamma$  & 0.000 & 0.048 & 0.048 & 0.048 & 0.048 & 0.048 & 0.049 \\ 
BCC  &  V  &  $\Gamma$  & 0.000 & 0.039 & 0.037 & 0.039 & 0.039 & 0.039 & 0.040 \\ 
BCC  &  Cr  &  $\Gamma$  & 0.000 & 0.053 & 0.051 & 0.053 & 0.053 & 0.054 & 0.053 \\ 
FCC  &  Mn  &  $\Gamma$  & 0.000 & 0.071 & 0.068 & 0.071 & 0.071 & 0.071 & 0.071 \\ 
BCC  &  Fe  &  H  & 9.151 & 0.253 & 0.260 & 0.257 & 0.328 & 0.253 & 0.249 \\ 
HCP  &  Co  &  H  & -1.163 & 0.116 & 0.113 & 0.117 & 0.116 & 0.116 & 0.117 \\ 
FCC  &  Ni  &  L  & -1.891 & 0.163 & 0.158 & 0.164 & 0.164 & 0.164 & 0.164 \\ 
FCC  &  Cu  &  L  & -2.137 & 0.204 & 0.198 & 0.204 & 0.203 & 0.203 & 0.203 \\ 
DIA  &  Ge  &  $\Gamma$  & 0.000 & 0.292 & 0.298 & 0.297 & 0.291 & 0.288 & 0.291 \\ 
FCC  &  Sr  &  W  & 0.550 & 0.052 & 0.052 & 0.052 & 0.061 & 0.061 & 0.056 \\ 
HCP  &  Y  &  $\Gamma$  & 0.942 & 0.067 & 0.067 & 0.068 & 0.058 & 0.067 & 0.068 \\ 
HCP  &  Zr  &  $\Gamma$  & 0.693 & 0.113 & 0.112 & 0.114 & 0.112 & 0.114 & 0.114 \\ 
BCC  &  Nb  &  H  & 4.322 & 0.613 & 0.643 & 0.632 & 0.914 & 0.659 & 0.635 \\ 
BCC  &  Mo  &  H  & 5.826 & 0.723 & 0.739 & 0.728 & 1.002 & 0.728 & 0.727 \\ 
HCP  &  Tc  &  $\Gamma$  & 0.714 & 0.123 & 0.123 & 0.123 & 0.123 & 0.118 & 0.119 \\ 
HCP  &  Ru  &  $\Gamma$  & -0.534 & 0.299 & 0.297 & 0.299 & 0.295 & 0.280 & 0.280 \\ 
FCC  &  Rh  &  L  & -3.742 & 0.282 & 0.282 & 0.283 & 0.281 & 0.268 & 0.267 \\ 
FCC  &  Pd  &  X  & -0.006 & 0.288 & 0.288 & 0.289 & 0.289 & 0.274 & 0.274 \\ 
FCC  &  Ag  &  $\Gamma$  & -1.024 & 0.392 & 0.392 & 0.396 & 0.396 & 0.398 & 0.399 \\ 
DIA  &  Sn  &  $\Gamma$  & 2.135 & 0.461 & 0.492 & 0.481 & 0.448 & 0.472 & 0.475 \\ 
FCC  &  Xe  &  $\Gamma$  & 0.000 & 1.338 & 1.417 & 1.377 & 1.339 & 1.370 & 1.371 \\ 
BCC  &  Ba  &  H  & 4.602 & 0.420 & 0.490 & 0.422 & 0.472 & 0.456 & 0.476 \\ 
HCP  &  Lu  &  H  & 0.767 & 0.300 & 0.336 & 0.336 & 0.332 & 0.327 & 0.327 \\ 
HCP  &  Hf  &  K  & -0.334 & 0.323 & 0.392 & 0.354 & 0.290 & 0.356 & 0.355 \\ 
BCC  &  Ta  &  P  & 0.000 & 0.645 & 0.730 & 0.643 & 0.659 & 0.630 & 0.633 \\ 
BCC  &  W  &  H  & 0.000 & 0.718 & 0.749 & 0.726 & 0.727 & 0.716 & 0.716 \\ 
HCP  &  Re  &  A  & -0.728 & 0.435 & 0.364 & 0.473 & 0.485 & 0.480 & 0.480 \\ 
HCP  &  Os  &  H  & 0.000 & 0.650 & 0.671 & 0.649 & 0.639 & 0.652 & 0.652 \\ 
FCC  &  Ir  &  $\Gamma$  & -2.716 & 0.827 & 0.853 & 0.834 & 0.835 & 0.836 & 0.838 \\ 
FCC  &  Pt  &  $\Gamma$  & -2.177 & 0.975 & 1.014 & 0.983 & 0.972 & 0.983 & 0.983 \\ 
FCC  &  Au  &  W  & 1.548 & 1.191 & 1.430 & 1.268 & 1.041 & 1.274 & 1.273 \\ 
HCP  &  Tl  &  $\Gamma$  & 10.978 & 1.219 & 1.178 & 1.165 & 1.247 & 1.282 & 1.283 \\ 
FCC  &  Pb  &  $\Gamma$  & 0.000 & 3.321 & 3.574 & 3.405 & 2.817 & 3.528 & 3.462 \\ 
BCC  &  Bi  &  $\Gamma$  & 0.000 & 4.148 & 4.583 & 4.142 & 3.776 & 4.120 & 4.121 \\ 
SCC  &  Po  &  $\Gamma$  & 0.000 & 3.192 & 3.474 & 3.291 & 3.035 & 3.255 & 3.245 \\ 
\hline
MAE & & & & & 0.051 & 0.015 & 0.057 & 0.021 & 0.019 \\
MSE & & & & & -0.044 & -0.012 & 0.011 & -0.016 & -0.014 \\
SD & & & & & 0.100 & 0.027 & 0.131 & 0.040 & 0.032 \\
MAX & & & & & 0.435 & 0.099 & 0.504 & 0.207 & 0.141 \\

\hline
\hline

\end{tabular}
\label{table_elements}
\end{table*}

\begin{table*}[tbp]
\centering
\begin{threeparttable}
\caption{SO splittings (in eV) for compound semiconductors; columns as in Table~\ref{table_alkali_halides}.}

\setlength{\tabcolsep}{4pt}
\begin{tabular}{l l c c c c c c c c}
\hline\hline

  &  & 
&   &\multicolumn{2}{c}{Ref.~SO Split (eV)~\cite{PhysRevMaterials.1.033803}}
&  \multicolumn{4}{c}{PBE-HGH SO Split (eV)} \\

\cmidrule(r){5-6}
\cmidrule(l){7-10}

& & & & WIEN2k &  FHI-aims & ABINIT & \multicolumn{3}{c}{CP2K} \\
\cline{8-10}

 \shortstack[c]{Crystal \\ structure} & Material &  \shortstack[c]{k-\\point} & \shortstack[c]{$\epsilon - \epsilon_{\mathrm{VBM}}(\mathbf{k})$ \\ (eV), CP2K \\ (DZVP)}
 & \shortstack[c]{APW+$p^{1/2}$ \\ SOC \\ SC}
 & \shortstack[c]{NAO \\ SOC \\ NSC}
 & \shortstack[c]{PW}
 & \shortstack[c]{DZVP}
 & \shortstack[c]{TZVP}
 & \shortstack[c]{TZV2P} \\
\hline

ZB  &  AlP  &  $\Gamma$  & 0.000 & 0.060 & 0.060 & 0.060 & 0.059 & 0.059 & 0.060 \\ 
RS  &  MgS  &   $\Gamma$  & -0.002 & 0.094 & 0.093 & 0.094 & 0.091 & 0.092 & 0.093 \\ 
WUR  &  ZnO  &  H  & -2.506 & 0.277 & 0.269 & 0.302 & 0.290 & 0.291 & 0.291 \\ 
WUR  &  ZnS  &  $\Gamma$  & 0.000 & 0.032 & 0.031 & 0.032* & 0.032 & 0.032 & 0.033 \\ 
ZB  &  ZnS  &  $\Gamma$  & 0.000 & 0.059 & 0.059 & 0.059* & 0.060 & 0.062 & 0.062 \\ 
WUR  &  GaN  &  $\Gamma$  & 10.146 & 0.212 & 0.220 & 0.220 & 0.213 & 0.219 & 0.220 \\ 
ZB  &  GaP  &  $\Gamma$  & 3.925 & 0.165 & 0.167 & 0.162 & 0.163 & 0.167 & 0.167 \\ 
ZB  &  BAs  &  $\Gamma$  & 0.000 & 0.206 & 0.210 & 0.206 & 0.197 & 0.209 & 0.208 \\ 
ZB  &  AlAs  &  $\Gamma$  & 0.000 & 0.297 & 0.302 & 0.295 & 0.294 & 0.299 & 0.299 \\ 
ZB  &  GaAs  &  $\Gamma$  & 0.000 & 0.332 & 0.340 & 0.338 & 0.328 & 0.338 & 0.338 \\ 
RS  &  MgSe  & $\Gamma$  & -0.003 & 0.420 & 0.429 & 0.421 & 0.421 & 0.425 & 0.428 \\ 
ZB  &  ZnSe  &  $\Gamma$ & 0.000  & 0.379 & 0.390 & 0.387 & 0.379 & 0.384 & 0.385 \\ 
WUR  &  CdS  &  $\Gamma$ & 6.529 & 0.327 & 0.360 & 0.341 & 0.362 & 0.412 & 0.360 \\ 
ZB  &  CdS  & $\Gamma$  & 6.620 & 0.400 & 0.436 & 0.415 & 0.454 & 0.582 & 0.433 \\ 
WUR  &  CdSe  & $\Gamma$  & 5.920 & 0.321 & 0.352 & 0.337 & 0.347 & 0.402 & 0.374 \\ 
ZB  &  CdSe  &  $\Gamma$ & 6.023 & 0.394 & 0.429 & 0.410 & 0.434 & 0.557 & 0.448 \\ 
WUR  &  InN  &  $\Gamma$  & 9.428 & 0.545 & 0.597 & 0.567 & 0.629 & 0.557 & 0.555 \\ 
ZB  &  InP  &  $\Gamma$  & 4.154 & 0.443 & 0.478 & 0.451 & 0.442 & 0.446 & 0.441 \\ 
ZB  &  InAs  &  $\Gamma$ & 3.954 & 0.454 & 0.491 & 0.468 & 0.443 & 0.456 & 0.455 \\ 
ZB  &  AlSb  &  $\Gamma$ & 0.000 & 0.657 & 0.700 & 0.669 & 0.659 & 0.650 & 0.651 \\ 
ZB  &  GaSb  &  $\Gamma$ & 0.000 & 0.591 & 0.602 & 0.594 & 0.627 & 0.641 & 0.618 \\ 
ZB  &  InSb  &  $\Gamma$ & 0.000 & 0.730 & 0.780 & 0.752 & 0.734 & 0.734 & 0.737 \\ 
ZB  &  ZnTe  &  $\Gamma$ & 0.000 & 0.888 & 0.934 & 0.895 & 0.872 & 0.885 & 0.885 \\ 
ZB  &  CdTe  & $\Gamma$  & 0.000 & 0.858 & 0.905 & 0.864 & 0.852 & 0.856 & 0.855 \\ 
ZB  &  HgS  & $\Gamma$  & 6.171 & 1.389 & 1.558 & 1.443 & 1.352 & 1.436 & 1.433 \\ 
ZB  &  HgSe  &  $\Gamma$ & 5.608 & 1.370 & 1.518 & 1.426 & 1.311 & 1.414 & 1.416 \\ 
ZB  &  HgTe  &  $\Gamma$ & 4.327 & 1.195 & 1.359 & 1.243 & 1.145 & 1.222 & 1.227 \\ 
RS  &  PbS  &  $\Gamma$ & 7.305 & 2.519 & 2.796 & 2.494 & 2.156 & 2.483 & 2.477 \\ 
RS  &  PbSe  &  $\Gamma$ & 6.552 & 2.364 & 2.612 & 2.363 & 2.051 & 2.337 & 2.319 \\ 
RS  &  PbTe  &  $\Gamma$ & 5.489 & 2.136 & 2.345 & 2.164 & 1.912 & 2.095 & 2.081 \\ 
\hline
MAE & & & & & 0.058 & 0.015 & 0.047 & 0.029 & 0.018 \\
MSE & & & & & -0.057 & -0.013 & 0.027 & -0.021 & -0.008 \\
SD & & & & & 0.079 & 0.018 & 0.098 & 0.050 & 0.026 \\
MAX & & & & & 0.277 & 0.056 & 0.363 & 0.182 & 0.055 \\
\hline
\hline

\end{tabular}
\label{table_cs}
\begin{tablenotes}[flushleft]
\footnotesize
\item[*] ABINIT value obtained with norm-conserving fully-relativistic PPs (ONCVPSP) from pseudo-dojo v0.5 dataset.\cite{VANSETTEN201839, PhysRevB.88.085117}
\end{tablenotes}
\end{threeparttable}
\end{table*}

\begin{table*}[t!]
\centering
\begin{threeparttable}
\caption{Comparison of valence-band spin-orbit (SO) splittings (in eV) for selected compound semiconductors calculated using the PBE functional with available experimental values and previous theoretical benchmark results obtained from Ref.~\citenum{PhysRevMaterials.1.033803}. All values are evaluated at the $\Gamma$ point, except for the lead chalcogenides, for which SO splittings at both the $\Gamma$ and X points are reported. Benchmark settings are used in CP2K and ABINIT.}
\setlength{\tabcolsep}{4pt}
\begin{tabular}{l c c c c c c c c}
\hline\hline
  
&    &\multicolumn{2}{c}{AE SO Split (eV)~\cite{PhysRevMaterials.1.033803}}
& \multicolumn{4}{c}{PBE-HGH SO Split (eV)} & Expt.~SO Split (eV)\\

\cmidrule(r){3-4}
\cmidrule(l){5-8}

 & & WIEN2k &  FHI-aims & ABINIT &  \multicolumn{3}{c}{CP2K} & \\
\cline{6-8}

Material &  \shortstack[c]{k-\\point} & \shortstack[c]{APW+$p^{1/2}$ \\ SOC \\ SC}
 & \shortstack[c]{NAO \\ SOC \\ NSC}
 & \shortstack[c]{PW}
 & \shortstack[c]{DZVP}
 & \shortstack[c]{TZVP}
 & \shortstack[c]{TZV2P} &  \\
\hline

C\tnote{a}   &  $\Gamma$  & 0.01 & 0.01 & 0.01 & 0.01 & 0.01 & 0.01 & 0.01 [\tabcitenum{madelung2004semiconductors}]\\ 
Si  &  $\Gamma$  & 0.05 & 0.05 & 0.05 & 0.05 & 0.05 & 0.05 & 0.04 [\tabcitenum{madelung2004semiconductors}]\\ 
ZnS\tnote{b} &  $\Gamma$  & 0.03 & 0.03 & 0.03* & 0.03 & 0.03 & 0.03 & 0.09 [\tabcitenum{madelung2004semiconductors}]\\ 
GaN\tnote{c} &  $\Gamma$  & 0.01 & 0.01 & 0.01* & 0.02 & 0.02 & 0.02 & 0.02 [\tabcitenum{adachi2004handbook}]\\ 
GaP &  $\Gamma$  & 0.08 & 0.08 & 0.08* & 0.09 & 0.09 & 0.09 & 0.08-0.10 [\tabcitenum{adachi2004handbook}]\\ 
AlAs &  $\Gamma$  & 0.30 & 0.30 & 0.30 & 0.29 & 0.30 & 0.30 & 0.28-0.33 [\tabcitenum{adachi2004handbook}]\\ 
GaAs &  $\Gamma$  & 0.33 & 0.34 & 0.34 & 0.33 & 0.34 & 0.34 & 0.34 [\tabcitenum{adachi2004handbook}]\\ 
ZnSe &  $\Gamma$  & 0.38 & 0.39 & 0.39 & 0.38 & 0.38 & 0.39 & 0.40 [\tabcitenum{madelung2004semiconductors}]\\ 
CdS &  $\Gamma$  & 0.07 & 0.07 & 0.06 & 0.07 & 0.07 & 0.07 & 0.06 [\tabcitenum{madelung2004semiconductors}]\\ 
CdSe &  $\Gamma$  & 0.38 & 0.39 & 0.38 & 0.38 & 0.38 & 0.38 & 0.42 [\tabcitenum{madelung2004semiconductors}]\\ 
InP &  $\Gamma$  & 0.10 & 0.10 & 0.10* & 0.10 & 0.10 & 0.10 & 0.10-0.12 [\tabcitenum{adachi2004handbook}] \\ 
AlSb &  $\Gamma$  & 0.66 & 0.70 & 0.67 & 0.66 & 0.65 & 0.65 & 0.67 [\tabcitenum{adachi2004handbook}]\\ 
ZnTe &  $\Gamma$  & 0.89 & 0.93 & 0.89 & 0.87 & 0.89 & 0.89 & 0.91 [\tabcitenum{madelung2004semiconductors}]\\ 
CdTe &  $\Gamma$  & 0.86 & 0.91 & 0.86 & 0.85 & 0.86 & 0.86 & 0.80 [\tabcitenum{madelung2004semiconductors}]\\ 
HgSe &  $\Gamma$  & 0.23 & 0.25 & 0.24 & 0.23 & 0.24 & 0.24 & 0.38-0.40 [\tabcitenum{DOBROWOLSKA1980441, https://doi.org/10.1002/pssb.2220980108, Mycielski_1982}]\\ 
HgTe &  $\Gamma$  & 0.78 & 0.83 & 0.79 & 0.66 & 0.77 & 0.78 & 0.89-0.93 [\tabcitenum{PhysRevB.61.R5058, JANOWITZ200184}]\\ 
PbS &  $\Gamma$  & 0.36 & 0.37 & 0.31 & 0.36 & 0.39 & 0.38 & 0.30 [\tabcitenum{PhysRevB.18.3847}]\\ 
PbS & X & 0.32 & 0.33 & 0.29 & 0.32 & 0.33 & 0.33 & 0.20 [\tabcitenum{PhysRevB.18.3847}]\\ 
PbSe &  $\Gamma$  & 0.67 & 0.69 & 0.69 & 0.66 & 0.70 & 0.69 & 0.60, 0.75 [\tabcitenum{PhysRevB.18.3847, PhysRevB.40.5549}] \\ 
PbSe & X & 0.49 & 0.51 & 0.50 & 0.48 & 0.49 & 0.49 & 0.50, 0.55 [\tabcitenum{PhysRevB.18.3847, PhysRevB.40.5549}]\\ 
PbTe &  $\Gamma$  & 1.12 & 1.18 & 1.14 & 1.11 & 1.13 & 1.13 & 1.15, 1.10 [\tabcitenum{PhysRevB.18.3847, PhysRevB.40.5549}]\\ 
PbTe & X & 0.72 & 0.77 & 0.72 & 0.71 & 0.72 & 0.71 & 0.90, 1.10 [\tabcitenum{PhysRevB.18.3847, PhysRevB.40.5549}]\\ 
\hline
MAE	& & 0.05 & 0.05 & 0.05 & 0.06 & 0.05 & 0.05 \\
MSE	& & 0.03 & 0.01 & 0.03 & 0.03 & 0.02 & 0.02 \\
SD	& & 0.08 & 0.08 & 0.08 & 0.09 & 0.08 & 0.08 \\
MAX	& & 0.28 & 0.23 & 0.28 & 0.29 & 0.28 & 0.29 \\

\hline
\hline

\end{tabular}
\label{cs_expt}
\begin{tablenotes}[flushleft]
\footnotesize
\item[a] Diamond structure.
\item[b] Wurtzite structure.
\item[c] Cubic zinc-blende structure.
\item[*] ABINIT value obtained with norm-conserving fully-relativistic PPs (ONCVPSP) from pseudo-dojo v0.5 dataset.\cite{VANSETTEN201839, PhysRevB.88.085117}
\end{tablenotes}
\end{threeparttable}

\vspace{10em}
\end{table*}

Figures~\ref{fig:pwvsgto}(a) and \ref{fig:pwvsgto}(b) assess
the Gaussian-basis convergence by comparing CP2K with ABINIT
calculations performed using a converged plane-wave cutoff.
Because the functional, crystal structures, and HGH pseudopotentials are
identical, the resulting deviations measure the
accuracy of the Gaussian basis representation used in CP2K.
This two-step benchmark closely parallels the general error-separation strategy recently formulated for CP2K, in which a Gaussian-basis calculation is first compared with a systematic plane-wave calculation at fixed pseudopotential and the pseudopotential is subsequently assessed against an all-electron reference.\cite{Mirhosseini2026UZH}.

For the alkali halide crystals, the SO splittings converge rapidly with
basis-set size.
Already with DZVP, the mean absolute error (MAE) between CP2K and ABINIT is
approximately 10~meV and the mean absolute relative error
(MARE) is below 2~\%.
The benchmarked
alkali-halide splittings in Figure~\ref{fig:pwvsgto} include SO splittings at the VBM, which are apparently already well represented by the DZVP basis.

The basis-set dependence is stronger for the elemental
materials.
In this set, several SO splittings of  unoccupied states
several electronvolts above the VBM are present, with the
highest state lying approximately 11~eV above it.
The simultaneous presence of high-lying unoccupied states and
heavy elements up to Po with large SO splittings makes this set more demanding for a localized
Gaussian basis.
The TZV2P basis set achieves a MAE between CP2K and ABINIT to below
20~meV, corresponding to a MARE of approximately 3\%.
The compound semiconductors show a similar accuracy,
because this set also contains splittings of high-lying
conduction states and compounds with heavy elements.
With TZV2P, the MAE is again approximately 20~meV and the MARE is approximately 3\%.
Thus, the largest MOLOPT-GTH basis used here provides
consistent agreement with the basis-set-converged plane-wave
results across all three material classes and is the
appropriate default for general applications.

A notable basis-set issue arises for the semicore splittings of rock-salt \ce{CsF}, \ce{CsCl} in the CsCl and rock-salt structures, and \ce{CsI} in the CsCl structure, listed in Table~\ref{table_alkali_halides}.
These splittings involve Cs semicore states lying approximately 5 to 7~eV below the VBM.
For Cs, all three standard MOLOPT-GTH basis sets used here have a largest Gaussian exponent of only $1.0~a_0^{-2}$ and therefore lack sufficiently tight primitives to describe the near-core radial variation of these states and feature a strongly increased MAE of 145~meV with TZV2P.
We augmented each basis with seven uncontracted $s$ primitives and seven uncontracted $p$ primitives with larger exponents.
After this augmentation, the SO splittings obtained with DZVP, TZVP, and TZV2P all agree with ABINIT within 10~meV for the four crystals, see Table~\ref{table_alkali_halides}.
This result shows that the original discrepancy is caused by basis-set incompleteness for semicore states.
Consequently, calculations targeting semicore SO splittings should explicitly test the convergence with respect to tight  Gaussian primitives.

Figures~\ref{fig:pwvsgto}(c) and \ref{fig:pwvsgto}(d) compare
the TZV2P-CP2K SO splittings with the self-consistent
APW+$p_{1/2}$ SOC calculations from WIEN2k and the
non-self-consistent numeric atom-centered orbital (NAO) SOC
calculations from FHI-aims.
The deviations from WIEN2k are essentially of the same
magnitude as those between CP2K and ABINIT.
For the elemental materials and compound semiconductors, the
MAEs are approximately 20~meV and the MAREs are approximately
3\%, while the deviations are  smaller for the alkali
halides.
This agreement is particularly remarkable because the WIEN2k
reference differs not only in its basis representation but
also in using an all-electron, self-consistent treatment of
SOC.
The deviations from FHI-aims are somewhat larger, reaching
approximately 50~meV and 5\% for the elemental materials and
compound semiconductors.

In Table~\ref{cs_expt} we additionally compare SO splittings of valence bands  with experiment.
All computational approaches yield similar MAEs between 50 and 60 meV, with comparable mean signed errors and
standard deviations, see the bottom of the table.
The absence of a systematic advantage for either the
all-electron, pseudopotential, self-consistent, or
non-self-consistent SOC treatments shows that the remaining
deviations from experiment are not primarily controlled by the
representation of SOC.
Instead, they mainly reflect limitations shared by the
underlying PBE electronic structure and, for several materials,
the spread among the available experimental values.
Having established this accuracy for bulk crystals, we next
examine whether the method also reproduces the SOC-induced
surface states of \ce{Bi2Te3}.

\section{Surface states of \ce{Bi2Te3}}\label{sec:bi2te3_surface}

\begin{figure}[t!] 
\centering 

\begin{subfigure}{0.48\textwidth} 
\caption{}\vspace{-3pt}\includegraphics[width=\linewidth]{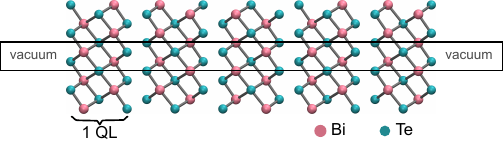} 
\end{subfigure}%

\begin{subfigure}{0.48\textwidth} 
\caption{}\vspace{-3pt}
\includegraphics[width=\linewidth]{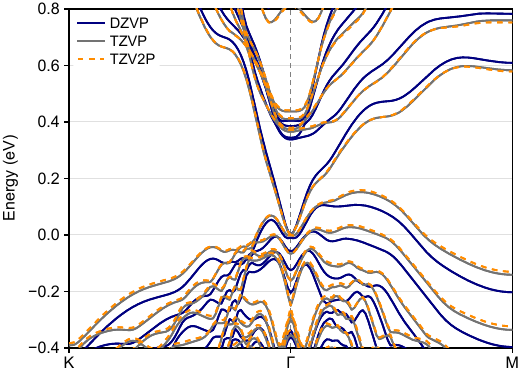} 
\end{subfigure}%

\begin{subfigure}{0.48\textwidth} 
\caption{}\vspace{-3pt}\includegraphics[width=\linewidth]{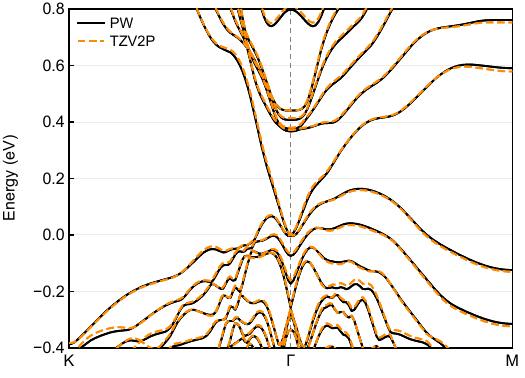} 
\end{subfigure}

\caption{Atomic structure and PBE-HGH-SOC band structures of the
five-QL \ce{Bi2Te3} slab.
(a) Atomic geometry of the slab.
(b) CP2K band structures computed with the DZVP, TZVP, and TZV2P basis sets from the MOLOPT-GTH basis set family.
(c) Comparison of the plane-wave band structure computed with ABINIT (cutoff 25~Ha)
and the CP2K band structure computed with TZV2P.}
\label{fig:bi2te3} \end{figure}

A three-dimensional topological insulator is a semiconductor with an
energy gap in the bulk but conducting surface states that form a Dirac
cone.
In \ce{Bi2Te3}, strong spin-orbit coupling induces the band inversion
responsible for these topological surface states, and DFT calculations
including SOC reproduce the single surface Dirac cone observed
experimentally.
\cite{zhang2009topological,doi:10.1126/science.1173034,
PhysRevLett.105.266806,doi:10.1021/acs.jpclett.5b01586,
PhysRevB.87.035127}
To calculate this surface state within a periodically repeated unit
cell, the surface must be represented by a finite slab separated from
its periodic images by vacuum.
As illustrated in Figure~\ref{fig:bi2te3}(a), \ce{Bi2Te3} has a layered
structure composed of quintuple layers (QLs), each following the
sequence Te(1)-Bi-Te(2)-Bi-Te(1).
The slab must be sufficiently thick to suppress the hybridization
between states localized at its two opposite surfaces.
Previous first-principles calculations showed that a slab containing
five QLs is sufficient to recover a well-developed Dirac cone.
\cite{PhysRevLett.105.266806,PhysRevLett.105.186801}
We therefore use five QLs as the minimal slab for testing our SOC
implementation.

The five-QL slab contains 25 atoms and has the in-plane lattice
constants $a\eqt b\eqt4.386$\,\AA{}.
We choose a cell height of $c\eqt 112$\,\AA{}, which provides sufficient
vacuum between periodically repeated slabs.
The additional vacuum introduces only a small computational overhead
in the Gaussian-basis calculations with CP2K.
To test our SOC implementation, we compare CP2K calculations using
Gaussian basis sets and HGH pseudopotentials with plane-wave
calculations performed in ABINIT using the same HGH pseudopotentials.
Figure~\ref{fig:bi2te3}(b) shows that the DZVP band structure still
exhibits visible basis-set errors, whereas the TZVP and TZV2P results
are nearly indistinguishable by eye.
We therefore use TZV2P for the direct comparison with ABINIT in
Figure~\ref{fig:bi2te3}(c).
When SOC is treated in the same way in both codes, the TZV2P result reproduces the ABINIT
plane-wave band structure almost exactly, including the topological Dirac cone, with
deviations below 15~meV for the bands below and above the Dirac point.
This agreement confirms that the present implementation also provides
an accurate description of SOC in a structurally complex topological
surface slab.

\begin{figure*}[t!]
\centering
\captionsetup[subfigure]{skip=1pt, justification=centering, font={scriptsize}, labelfont={bf}}
\renewcommand{\sfdefault}{phv}\captionsetup[subfigure]{font+={sf}}
\begin{subfigure}[b]{0.4978\textwidth}\caption{\mbox{}\\ \mbox{}}%
  \raisebox{0.02175\linewidth}[\height][0pt]{\includegraphics[width=\linewidth]{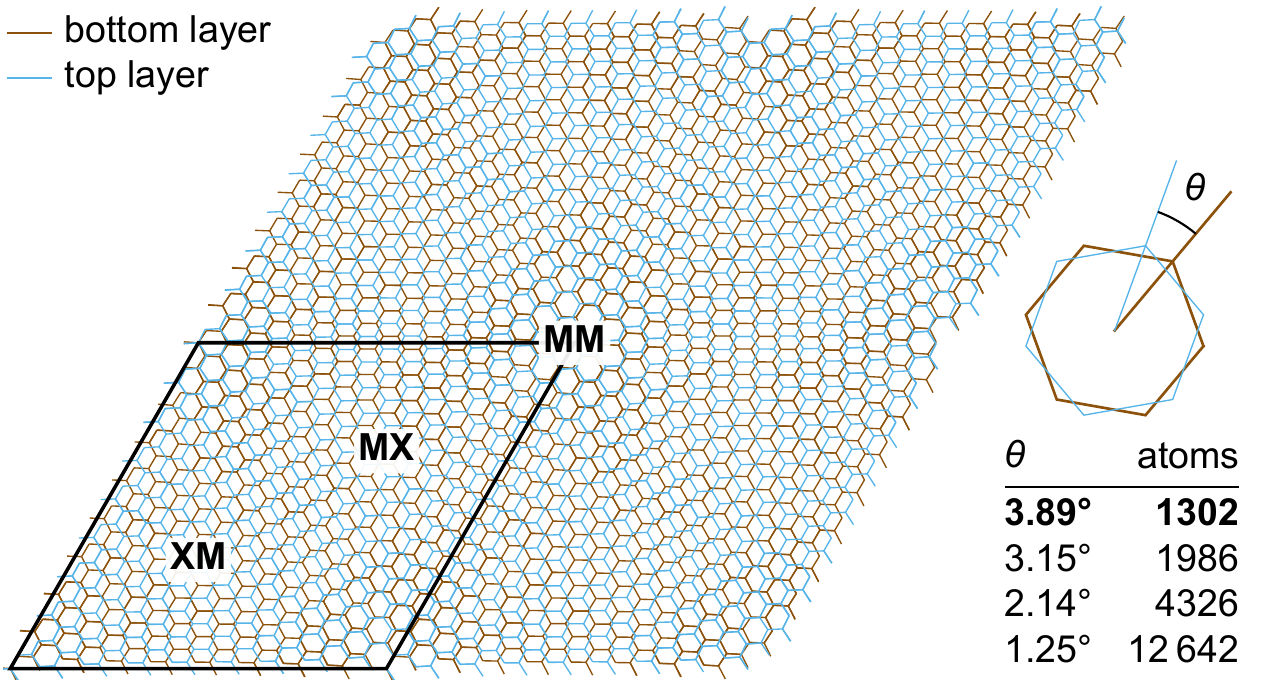}}\end{subfigure}\hfill%
\begin{subfigure}[b]{0.2470\textwidth}\caption{3.89\textdegree, 1302 atoms\\ without SOC}
  \includegraphics[width=\linewidth]{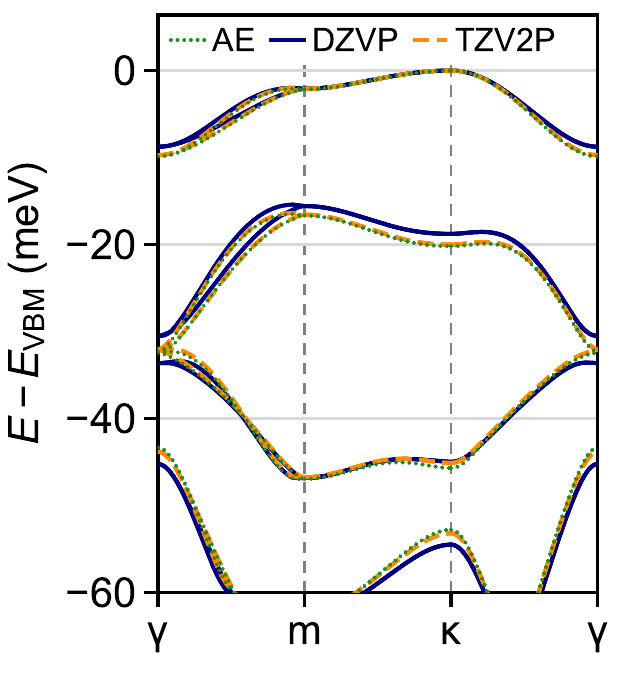}\end{subfigure}\hfill%
\begin{subfigure}[b]{0.2252\textwidth}\caption{2.14\textdegree, 4326 atoms\\ without SOC}
  \includegraphics[width=\linewidth]{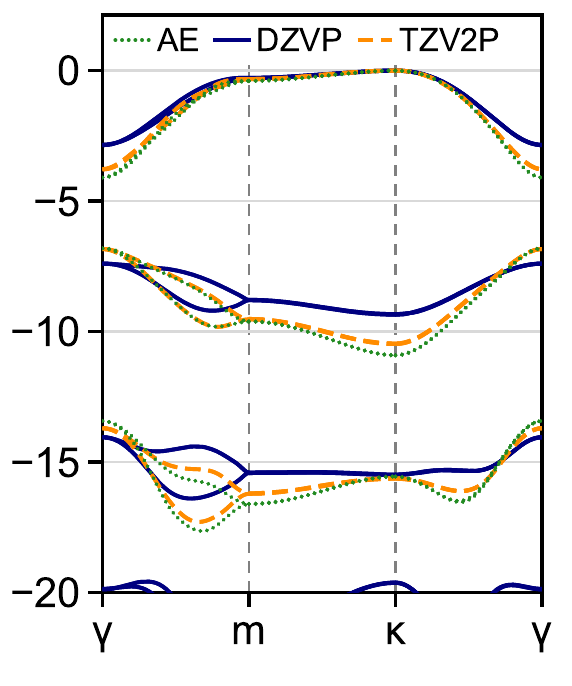}\end{subfigure}

\vspace{6pt}
\begin{subfigure}[b]{0.2470\textwidth}\caption{3.89\textdegree, 1302 atoms\\ with SOC}
  \includegraphics[width=\linewidth]{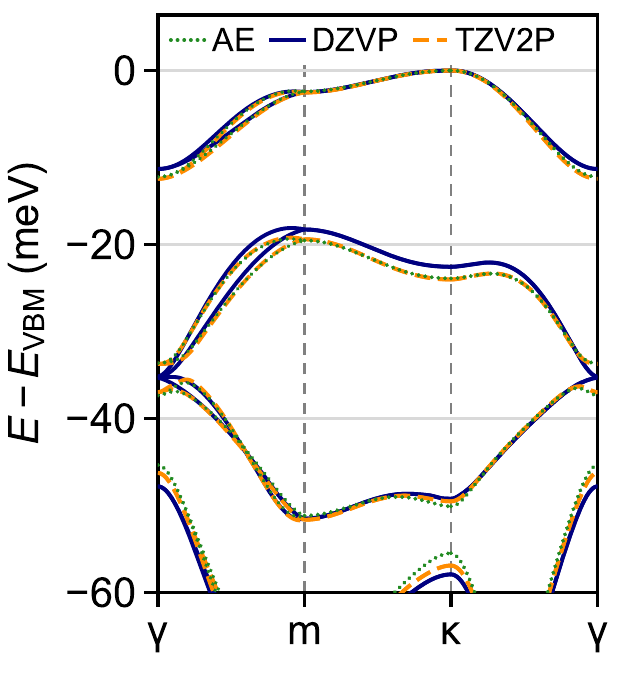}\end{subfigure}\hfill%
\begin{subfigure}[b]{0.2252\textwidth}\caption{3.15\textdegree, 1986 atoms\\ with SOC}
  \includegraphics[width=\linewidth]{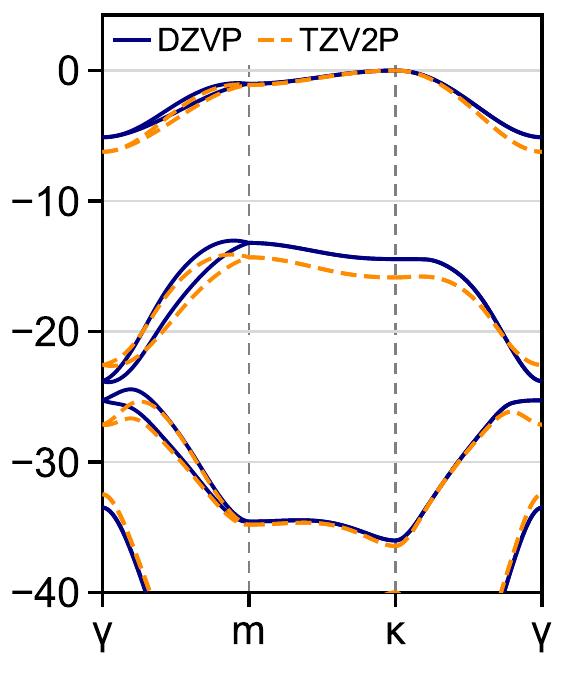}\end{subfigure}\hfill%
\begin{subfigure}[b]{0.2252\textwidth}\caption{2.14\textdegree, 4326 atoms\\ with SOC}
  \includegraphics[width=\linewidth]{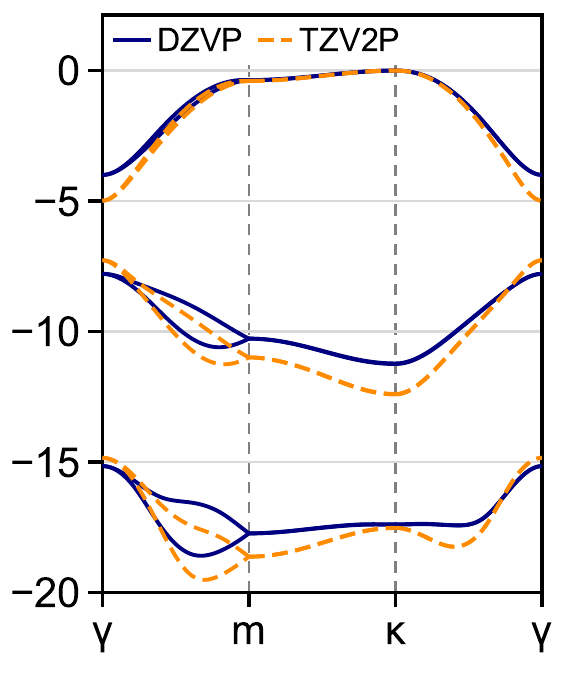}\end{subfigure}\hfill%
\begin{subfigure}[b]{0.2252\textwidth}\caption{1.25\textdegree, 12\,642 atoms\\ with SOC}
  \includegraphics[width=\linewidth]{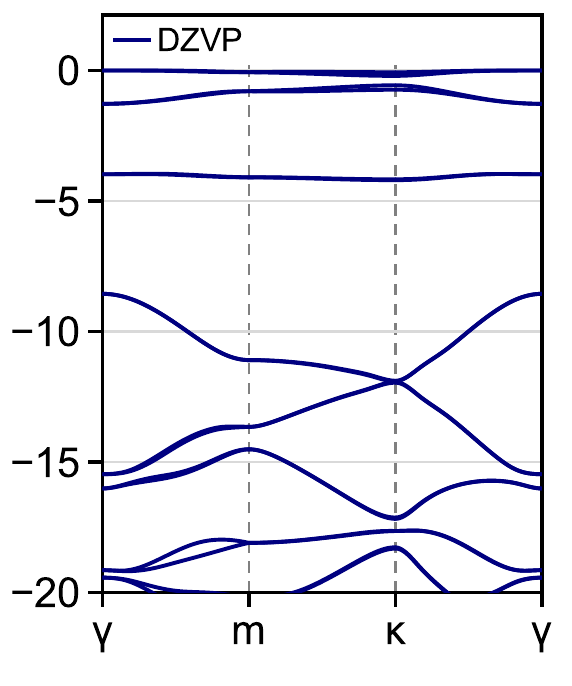}\end{subfigure}
\caption{Moir\'e valence bands of twisted bilayer \ce{MoTe2}.
(a)~Top view of $2\timest2$ moir\'e cells at twist angle $\theta\eqt3.89^\circ$ with one moir\'e cell (black) and the MM, MX and XM stacking regions. The inset defines $\theta$ (not to scale); the table lists the twist angles and numbers of atoms of the four cells, with the drawn structure in bold. Structures from Ref.~\citenum{zhang2024polarization}.
(b,\,c)~Bands without SOC at $3.89^\circ$ and $2.14^\circ$: CP2K with HGH pseudopotentials and the DZVP and TZV2P basis sets, and AE bands from FHI-aims (dotted lines).
(d--g)~Bands with SOC (PBE-HGH-SOC, SOC windows $W_\mathrm{o}\eqt W_\mathrm{v}\eqt0.25$\,eV) at the four twist angles; (d) includes the AE energies with SOC, and (g) shows DZVP only.
Energies are relative to the valence-band maximum; the energy ranges differ between the plots.}
\label{fig:moire}
\end{figure*}

\section{Moir\'e bands of twisted \ce{MoTe2}}
\label{sec:mote2}
Moir\'e superlattices of two-dimensional crystals are a platform for studying correlated and topological phases of matter~\cite{andrei2021marvels, mak2022semiconductor}.
Twisted bilayer \ce{MoTe2} shows integer and fractional quantum anomalous Hall states at twist angles of $\theta\approx3.5$--$3.85^\circ$~\cite{park2023observation,PhysRevX.13.031037} and a fractional quantum spin Hall state at $2.1^\circ$~\cite{kang2024evidence}.
These phases emerge from narrow spin-valley-locked moir\'e valence bands.
Systematic first-principles calculations of band structures are therefore the first necessary step to understand such observations.
The moir\'e cell grows rapidly with decreasing twist angle and reaches thousands to tens of thousands of atoms, which is a challenge for DFT calculations.
In addition, the band structure, and in particular the band topology, is sensitive to the lattice relaxation~\cite{zhang2024polarization,mao2024transfer}.

DFT calculations of such cells have been reported~\cite{zhang2024polarization,PhysRevB.109.205121,mao2024transfer}  with pseudopotentials, localized basis functions and structures relaxed by machine-learned force fields for twist angles of $1.25^\circ$ (12\,642 atoms)\cite{zhang2024polarization} and $1.1^\circ$ (15\,666 atoms)~\cite{mao2024transfer}.
The resulting bands serve as training data for machine-learned Hamiltonians that extrapolate to even smaller twist angles~\cite{mao2024transfer, bao2025transfer}. 
We also report such large-scale calculations with HGH-SOC and benchmark them also to all-electron calculations with FHI-aims.

We take the relaxed structures of Ref.~\citenum{zhang2024polarization} and compute PBE-HGH-SOC bands at twist angles of $3.89^\circ$, $3.15^\circ$, $2.14^\circ$ and $1.25^\circ$, which correspond to moir\'e cells with 1302, 1986, 4326 and 12\,642 atoms [Figure~\ref{fig:moire}(a)].
We first assess the accuracy by comparison with AE bands from FHI-aims.
Without SOC, the uppermost valence bands computed with the HGH pseudopotentials and the TZV2P basis set agree with the AE bands within about 1~meV, both at $3.89^\circ$ (1302 atoms) and at $2.14^\circ$ (4326 atoms) [Figure~\ref{fig:moire}(b,\,c)].
With SOC, we compare at $3.89^\circ$, where the deviation from the AE bands is at most 1.2~meV at $\gamma$, $\mathrm{m}$ and $\kappa$ [Figure~\ref{fig:moire}(d)].
With the smaller DZVP basis set, the deviations from the AE bands stay below 3~meV in all three comparisons.
The HGH pseudopotentials are thus shown to be accurate for moir\'e cells with up to 4326 atoms, and HGH-SOC is accurate for the cell with 1302 atoms.
We rely on this accuracy for the cells without AE bands with SOC, up to $1.25^\circ$ with 12\,642 atoms.

Figure~\ref{fig:moire}(d--g) shows the bands with SOC at the four twist angles, computed with SOC windows of $W_\mathrm{o}\eqt W_\mathrm{v}\eqt0.25$~eV; at $3.89^\circ$, these windows reproduce the bands computed with all states (Figure~\SFigMoSOC(b)).
The bands flatten with decreasing twist angle: the width of the uppermost band along the path decreases from 12~meV at $3.89^\circ$ to 6~meV at $3.15^\circ$ and 5~meV at $2.14^\circ$.
The second-highest valence bands reverse their dispersion between $3.15^\circ$ and $2.14^\circ$: at $3.15^\circ$, their energy increases from $\gamma$ toward $\mathrm{m}$ and $\kappa$ [Figure~\ref{fig:moire}(e)], whereas at $2.14^\circ$ it is highest at $\gamma$ and decreases toward $\mathrm{m}$ and $\kappa$ [Figure~\ref{fig:moire}(f)].
DZVP and TZV2P give the same dispersion at both twist angles, with band energies at $\gamma$, $\mathrm{m}$ and $\kappa$ that differ by at most 2~meV.
At $1.25^\circ$, computed with DZVP, the three uppermost bands lie within 4~meV, and each of them varies by less than 1~meV along the path [Figure~\ref{fig:moire}(g)].
Twisted bilayer \ce{MoTe2} thus exemplifies that HGH-SOC is able to compute band structures of moir\'e cells with more than 12\,000 atoms.

\section{Conclusion}

In this work, we benchmarked the SOC correction from HGH pseudopotentials in CP2K across a broad range of heavy-element systems. The existing
implementation had previously been validated only for a small set of transition-metal
dichalcogenide monolayers; we identified and corrected its limitation to specific
systems and established its accuracy for elemental solids, alkali halides, and compound
semiconductors, as well as for the surface states of the topological insulator
\ce{Bi2Te3}. Benchmarked against all-electron APW\,+\,$p_{1/2}$ and NAO references and
against same-pseudopotential plane-wave calculations in ABINIT, the Gaussian-basis CP2K
results reproduce SO splittings to within 4--16~meV across the three material classes
relative to the plane-wave reference. 

The principal advantage of the present approach is computational. For a system such as
the five-quintuple-layer \ce{Bi2Te3} slab, the Gaussian-basis SOC band structure is
obtained in a few CPU hours, whereas the corresponding plane-wave calculation is
substantially more demanding while yielding the same Dirac-cone features. Because the
SOC correction itself is perturbative and adds only a small fraction to the cost
of the underlying non-relativistic calculation; the method inherits the favourable
scaling of CP2K's Gaussian-basis framework. This opens the way to SOC-resolved
electronic-structure calculations for systems well beyond the reach of plane-wave
approaches; surfaces and interfaces, defected structures, and moiré
heterostructures.
As a first such application, we computed the moir\'e valence bands of twisted bilayer
\ce{MoTe2} for cells with up to 12\,642 atoms.

\begin{suppinfo}
SO splittings of Cs semicore states with additional tight basis functions; convergence of the ABINIT calculations with the plane-wave cutoff; band structures of all 88 crystals; plane-wave cutoff test for the \ce{Bi2Te3} slab; tests of the $\mathbf{k}$-point sampling and of the SOC window, settings of the all-electron calculations and comparison with SIESTA for twisted bilayer \ce{MoTe2}; proof that the SOC matrix is Hermitian (PDF).
\end{suppinfo}

\section*{Data availability}
The input and output files of all calculations of this work, the crystal structures and the scripts that generate the figures are available at \url{https://github.com/samalbibek/soc-benchmarking-bulk-surface}.

\section*{Code availability}
The SOC implementation is part of the open-source CP2K package and is available in its public repository at \url{https://github.com/cp2k/cp2k}.

\section*{Acknowledgments}
We thank J.~Fabian, D.~Golze, J.~Hutter, M.~Krack and T.~Naimer for helpful discussions and support. 
We acknowledge funding by the DFG  via the Emmy Noether Programme (project number 503985532) and CRC 1277 (project number 314695032, subproject A03). This work was supported by the DFG through Germany's Excellence Strategy--EXC 3112/1--533767171 (Center for Chiral Electronics). The authors gratefully acknowledge the computing time made available to them on the high-performance computers Noctua2~\cite{bauer2024noctua} and Otus~\cite{ehtesabi2025otussupercomputer} at the NHR Center Paderborn Center for Parallel Computing. This center is jointly supported by the Federal Ministry of Research, Technology and Space and the state governments participating in the National High-Performance Computing (NHR) joint funding program (www.nhr-verein.de/en/our-partners).

\section*{Notes}
The authors declare no competing financial interest.

\bibliography{reference}

\end{document}